\documentclass[11pt,a4paper]{article}
\usepackage[margin=27mm,marginparwidth=2cm]{geometry}
\usepackage[T1]{fontenc}
\usepackage{lmodern,microtype}
\AtBeginDocument{\DeclareFontShape{T1}{lmr}{m}{scit}{<->ssub*lmr/m/scsl}{}}
\usepackage{amsmath,amssymb,amsthm,mathtools}
\usepackage{booktabs,tabularx,array,enumitem}
\usepackage{xcolor,tikz}
\usepackage{todonotes}
\ifdefined\newcounteralias\else
  \usepackage{thm-restate}
\fi
\usetikzlibrary{arrows.meta}
\definecolor{deepteal}{HTML}{175752}
\definecolor{rulegray}{HTML}{52696C}
\definecolor{figwash}{HTML}{EFF5F3}
\usepackage[colorlinks=true,linkcolor=deepteal,citecolor=deepteal,urlcolor=deepteal]{hyperref}
\usepackage{bookmark}
\usepackage{cleveref}
\usepackage{xspace}
\hypersetup{pdftitle={Kernel lower bounds from deterministic OR- and AND-cross-composition},pdfauthor={}}
\setlist[enumerate]{leftmargin=*,itemsep=3pt,topsep=5pt}
\setlist[itemize]{leftmargin=*,itemsep=2pt,topsep=4pt}
\newtheorem{theorem}{Theorem}

\crefname{claim}{claim}{claims}
\Crefname{claim}{Claim}{Claims}
\newtheorem{lemma}[theorem]{Lemma}
\newtheorem{corollary}[theorem]{Corollary}

\newtheorem{observation}[theorem]{Observation}
\ifdefined\newcounteralias
  \usepackage{thm-restate}
\fi
\Crefname{lemma}{Lemma}{Lemmas}
\crefname{observation}{observation}{observations}
\Crefname{observation}{Observation}{Observations}
\crefname{subsection}{subsection}{subsections}
\Crefname{subsection}{Subsection}{Subsections}

\theoremstyle{definition}
\newcommand{\NP}{\mathsf{NP}}
\newcommand{\coNP}{\mathsf{coNP}}
\newcommand{\SAT}{\textsc{SAT}\xspace}
\newcommand{\CSAT}{\textsc{Circuit-SAT}\xspace}
\newcommand{\F}{\mathbb F_2}
\newcommand{\poly}{\operatorname{poly}}
\newcommand{\row}{\operatorname{row}}
\newcommand{\enc}[1]{\langle #1\rangle}
\newcommand{\bits}{\{0,1\}}

\DeclareMathOperator{\rank}{rank}
\newcommand{\pathprob}{\ensuremath{k}\textnormal{-\textsc{Path}}}
\newcommand{\colprob}{\textnormal{\scshape 3-Colorability}}
\newcommand{\clq}{\textnormal{\scshape Clique}}

\newcolumntype{Y}{>{\raggedright\arraybackslash}X}
\title{Kernelization lower bounds under $\mathrm{NP}\ne\mathrm{coNP}$}
\author{%
  Fedor V. Fomin\thanks{Supported by the European Research Council
    (ERC) Advanced Grant NewPC (grant agreement No.~101199930).
    Funded by the European Union. Views and opinions expressed are,
    however, those of the authors only and do not necessarily reflect
    those of the European Union or the European Research Council
    Executive Agency. Neither the European Union nor the granting
    authority can be held responsible for them.}\hspace{0.7em}%
  and Petr A. Golovach\thanks{Supported by the Research Council of Norway
    through the project Extreme-Algorithms (grant No.~355137).}\\[0.4em]
  Department of Informatics, University of Bergen\\
  Bergen, Norway\\
  \texttt{fedor.fomin@uib.no}\qquad
  \texttt{petr.golovach@uib.no}
}
\begin{document}
\maketitle
\begin{abstract}
The classical framework for proving kernelization lower bounds,
developed by Bodlaender, Downey, Fellows, and Hermelin and based
on the results of Fortnow and Santhanam and of Drucker, rules
out polynomial kernels under the assumption that
\(\NP\not\subseteq\coNP/\mathrm{poly}\).

We show that, for deterministic OR- and AND-cross-compositions,
the same lower bounds hold under the weaker assumption
\(\NP\ne\coNP\). More precisely, if an \(\NP\)-hard language
admits a deterministic OR- or AND-cross-composition into a
parameterized problem \(Q\), then the existence of a deterministic
polynomial compression for \(Q\) implies \(\NP=\coNP\).
We also obtain quantitative lower bounds on the degree of
polynomial kernels and extend our approach to lossy kernels.

Our proofs are considerably simpler than the previous proofs
of compression lower bounds. 
\end{abstract}
\IfFileExists{erc-eu.png}{%
  \vfill
  \begin{center}
    \includegraphics[width=25mm]{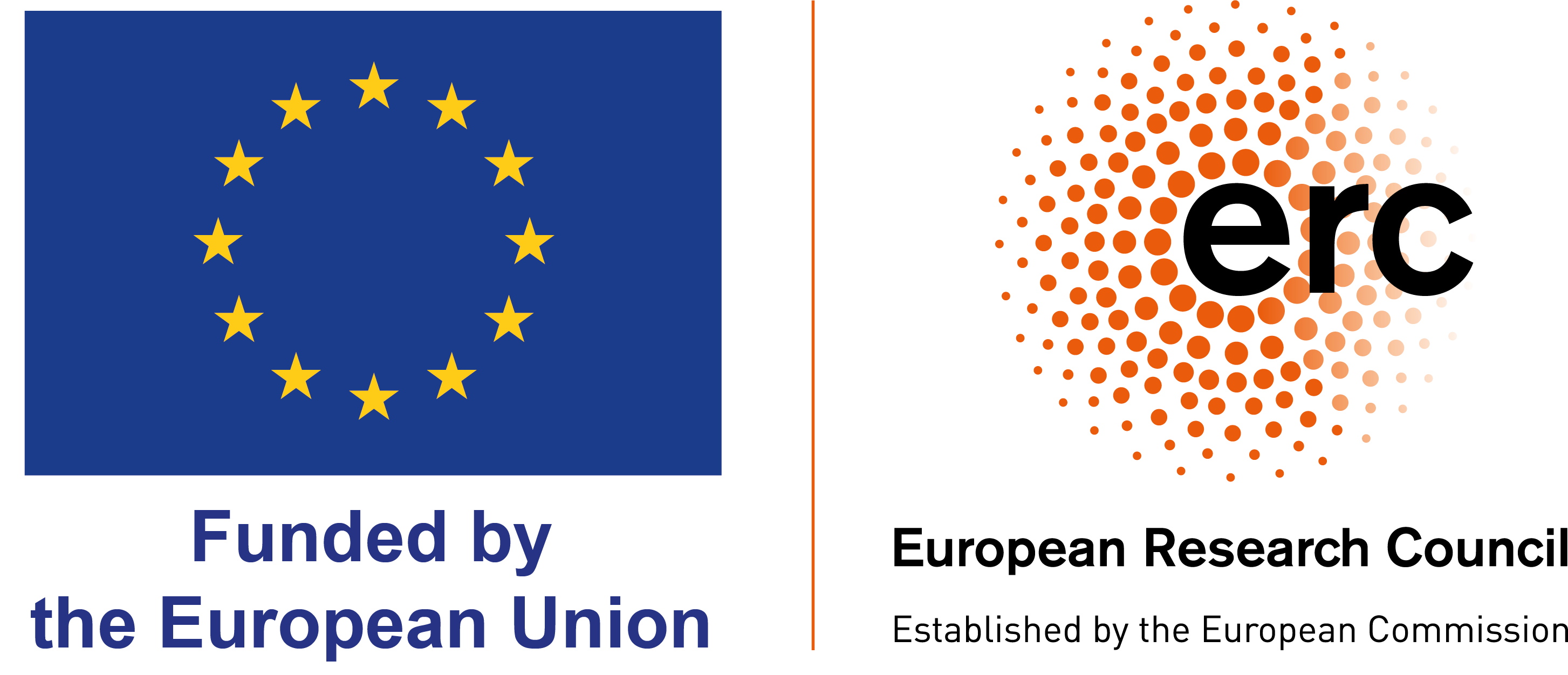}
  \end{center}
  \vspace*{5mm}%
}{\GenericWarning{}{Funding logo erc-eu.png missing from the manuscript folder}}
\newpage
\tableofcontents
\clearpage
\section{Introduction}\label{sec:intro}
In 2008, Fortnow and Santhanam~\cite{fs} studied how far one can
compress a list of Boolean formulas if all one wants to know is
whether at least one of them is satisfiable. Suppose that the longest
formula has length \(s\). Can a polynomial-time algorithm reduce
this question to a single instance of some decision problem using
only \(\poly(s)\) bits, \emph{independently of the number of formulas}?
They proved that such an algorithm would imply
\(\NP\subseteq\coNP/\mathrm{poly}\), collapsing the polynomial
hierarchy to its third level.

The result of Fortnow and Santhanam had a profound impact on the
development of the theory of kernelization in parameterized complexity.
Bodlaender, Downey, Fellows, and Hermelin~\cite{bdfh} introduced
the idea of \emph{composition}. Combined with the theorem of Fortnow
and Santhanam, this idea provided a general method for proving
kernelization lower bounds. The authors of the two papers shared the
\href{https://eatcs.org/index.php/component/content/article/20-eatcs-awards/1874-eatcs-ipec-nerode-prize-2014-laudatio}{2014 EATCS--IPEC Nerode Prize}
for this work.

To illustrate the method, consider \pathprob{}. Given a graph \(G\)
and an integer \(k\), we ask whether \(G\) contains a simple path
on \(k\) vertices. A polynomial kernel would allow us to reduce this
question in polynomial time to an equivalent instance of size
polynomial in \(k\), regardless of the size of \(G\).

Now take \(t\) graphs, each on \(n\) vertices, and form their disjoint
union. The union contains a path on \(n\) vertices if and only if at
least one of the graphs has a Hamiltonian path. Applying the kernel
with \(k=n\) would compress the OR of \(t\) instances of
\textsc{Hamiltonian Path} into \(\poly(n)\) bits. To compress a list
of \SAT instances, we could reduce each formula to
\textsc{Hamiltonian Path}, group the resulting graphs by their
number of vertices, and apply the same argument to each group.
The number of groups is polynomial in the length of the longest
formula. Thus a polynomial kernel for \pathprob{} would yield
exactly the compression considered by Fortnow and Santhanam.
More generally, the framework of Bodlaender, Downey, Fellows, and
Hermelin~\cite{bdfh} rules out polynomial kernels for many
parameterized problems unless \(\NP\subseteq\coNP/\mathrm{poly}\).

For \textsc{Treewidth}, the same graph operation gives rise to a
different type of composition. The treewidth of a disjoint union
is the maximum of the treewidths of its components. Thus the union
has treewidth at most \(k\) if and only if \emph{every} input graph
has treewidth at most \(k\). A polynomial kernel would now compress
an AND. Complementing the answer gives an OR of instances of a
\(\coNP\)-complete problem, so the argument for \SAT does not apply
directly.

Drucker~\cite{drucker} resolved the AND case, obtaining the same
inclusion \(\NP\subseteq\coNP/\mathrm{poly}\) even for certain
randomized compressions. In particular, his result rules out a
polynomial kernel for \textsc{Treewidth} parameterized by the width
bound \(k\) unless \(\NP\subseteq\coNP/\mathrm{poly}\).
For sufficiently strong OR- or AND-compression, Drucker also
established the uniform inclusion \(\NP\subseteq\mathsf{coAM}\)
via an Arthur--Merlin protocol.

Another line of research concerns quantitative kernelization lower
bounds. For problems that admit polynomial kernels, how small can
the degree of the polynomial be? Dell and van Melkebeek~\cite{dvm}
obtained lower bounds that answer this question for several problems.
For example, \textsc{Vertex Cover} admits a kernel with \(O(k^2)\)
edges, where \(k\) bounds the size of the cover. They showed that
a kernel with \(O(k^{2-\varepsilon})\) edges for any fixed
\(0<\varepsilon<2\) would imply \(\NP\subseteq\coNP/\mathrm{poly}\).

Lokshtanov, Panolan, Ramanujan, and Saurabh~\cite{lprs17,lprs}
introduced \emph{lossy kernelization}, which allows a controlled
loss in solution quality. They proved that even a constant-factor
approximate kernel of polynomial size for \textsc{Longest Path}
would imply \(\NP\subseteq\coNP/\mathrm{poly}\).

We revisit the complexity assumptions underlying these lower bounds.
For exact deterministic compression, we obtain a stronger conclusion
with significantly simpler proofs. If the OR or the AND of \SAT
instances can be compressed in polynomial time to a number of bits
polynomial in the length of the longest instance, then
\(\NP=\coNP\). Thus, in lower bounds for deterministic kernels
obtained by OR- or AND-cross-composition, we can replace the
assumption \(\NP\not\subseteq\coNP/\mathrm{poly}\) by the weaker
assumption \(\NP\ne\coNP\).

The proof for OR uses only the self-reducibility of \SAT and the
pigeonhole principle. It is simple enough to present in a first
graduate course in computational complexity. The key observation
is that \emph{we can certify that a branch of the search tree may
be discarded even if it contains a satisfying assignment}.\subsection{Our Results}\label{sec:intro-results}

Let \(L\) be a language. An exact deterministic \emph{OR-compressor}
for \(L\) takes a nonempty list of \(t\) strings of maximum length \(s\)
and outputs a string \(z\) in time polynomial in the total input
length. For a fixed target language \(L^*\), we require that
\(z\in L^*\) if and only if at least one entry belongs to \(L\).
For an \emph{AND-compressor}, we require that \(z\in L^*\) if and
only if every entry belongs to \(L\). We measure the output size in
bits and impose no complexity assumption on \(L^*\).
We use \emph{list compressor} for either type of algorithm.
We call the corresponding operations \emph{OR-compression}
and \emph{AND-compression}, respectively.

Given an OR-compressor for \SAT with output size \(\poly(s)\), Fortnow and
Santhanam~\cite{fs} obtain a polynomial-time verifier for
unsatisfiability that uses a polynomial-length advice string shared
by all formulas of a given length. Our first theorem removes this
advice.

\begin{restatable}{theorem}{introOR}\label{thm:intro-or}
If \SAT admits an exact deterministic OR-compressor with output size
\(\poly(s)\) into any fixed language, then
\(\overline{\SAT}\in\NP\) and hence \(\NP=\coNP\).
\end{restatable}

We obtain the same conclusion for AND. We state the result for
circuit satisfiability, where each circuit in the list may have
its own satisfying assignment.

\begin{restatable}{theorem}{introAND}\label{thm:intro-and}
If \CSAT admits an exact deterministic AND-compressor with output size
\(\poly(s)\) into any fixed language, then
\(\overline{\CSAT}\in\NP\) and hence \(\NP=\coNP\).
\end{restatable}

\paragraph{Lower bounds for polynomial kernels.}
Bodlaender, Jansen, and Kratsch~\cite{bjk} introduced
\emph{cross-composition}, which allows the source and target problems
to differ. An OR-cross-composition from a language \(L\) into a
parameterized decision problem \(Q\) combines \(t\) compatible inputs
of maximum length \(s\) in polynomial time into an instance
\((x,k)\) of \(Q\). Its answer is the OR of the input answers and
\(k\leq\poly(s+\log t)\). An AND-cross-composition uses AND instead.
Inputs are compatible if they belong to the same class of a
polynomial-time decidable equivalence relation with only polynomially
many classes on strings of length at most \(s\).

A polynomial \emph{compression} of \(Q\) maps \((x,k)\) in polynomial
time to a string of length polynomial in \(k\) whose membership in a
fixed language gives the answer to \((x,k)\). Every polynomial
kernel yields such a compression.

To see how \Cref{thm:intro-or,thm:intro-and} apply, suppose that
\(L\) is \(\NP\)-hard. Reduce each formula or circuit to \(L\),
remove duplicates, and compose and compress each compatibility class
separately~\cite{bjk}. If the longest reduced string has length \(u\),
each class contains fewer than \(2^{u+1}\) distinct strings. Thus the
logarithm of the class size is at most \(u+1\). Both the number of
classes and the output length for each class are polynomial in \(s\).
Encoding the outputs together gives the desired list compression.

\begin{restatable}{theorem}{main}\label{thm:main}
Let \(L\) be \(\NP\)-hard under deterministic polynomial-time many-one
reductions, and let \(Q\) be a parameterized decision problem.
Suppose that \(L\) admits a deterministic OR-cross-composition or a
deterministic AND-cross-composition into \(Q\). If \(Q\) admits a
deterministic polynomial compression into any fixed language, then
\(\NP=\coNP\). Consequently, unless \(\NP=\coNP\), \(Q\) admits
neither a deterministic polynomial compression nor a deterministic
polynomial kernel.
\end{restatable}

In particular, assuming \(\NP\ne\coNP\), neither \pathprob{} nor
\textsc{Treewidth} admits a deterministic polynomial kernel.
See \Cref{cor:list} for more examples.

\paragraph{Quantitative lower bounds.}
How much can the output length grow with the number \(t\) of inputs?
Our proofs still work for outputs of \(t^{1-\delta}\poly(s)\) bits
for any fixed \(0<\delta<1\), as in Dell's formulation of Drucker's
theorem~\cite{dell,drucker}. Following Dell and van Melkebeek~\cite{dvm},
Hermelin and Wu~\cite{hw}, and Bodlaender et al.~\cite{bjk}, we
translate this dependence on \(t\) into a lower bound on the degree
of a polynomial compression.
\begin{restatable}{theorem}{introQuant}\label{thm:intro-quant}
Let \(L\) be \(\NP\)-hard under deterministic polynomial-time
many-one reductions, let \(Q\) be a parameterized decision problem,
and let \(d>0\) be a constant. Suppose that \(L\) admits a
deterministic OR- or AND-cross-composition into \(Q\) in which
the parameter bound is replaced by the following condition.
For every \(\eta>0\), composing \(t\) compatible instances of
\(L\), each of length at most \(s\), produces an instance
\((x,k)\) of \(Q\) with
$
    k\leq c_\eta t^{1/d+\eta}p(s),
$
where \(p\) is a fixed polynomial and \(c_\eta\) is a constant
depending only on \(\eta\).
If \(Q\) admits a deterministic compression of size
\(O((k+1)^{d-\varepsilon})\) bits into a fixed language for some
constant \(0<\varepsilon<d\), then \(\NP=\coNP\).
\end{restatable}

Applying \Cref{thm:intro-quant} to the construction of Dell and
van Melkebeek~\cite{dvm} recovers the earlier exponents under the
weaker assumption \(\NP\ne\coNP\). In particular, no deterministic
kernel for \textsc{Vertex Cover} has \(O(k^{2-\varepsilon})\) edges
for any fixed \(0<\varepsilon<2\). More generally, for every fixed
integer \(d\geq2\) and constant \(0<\varepsilon<d\), no deterministic
kernel for \(d\)-\textsc{Hitting Set} has \(O(k^{d-\varepsilon})\)
sets. In both problems \(k\) bounds the solution size.
 
\paragraph{Lossy kernels.}
Lokshtanov et al.~\cite{lprs} developed the theory of
approximate kernelization, including a general framework for
establishing lower bounds on the size of approximate kernels.
In \Cref{sec:lossy}, we show that, under additional assumptions
on the solution lifting procedure, the lower bounds obtained
within their framework hold under the weaker assumption
\(\NP\ne\coNP\) in place of
\(\NP\not\subseteq\coNP/\mathrm{poly}\).

 \subsection{Overview of Methods}\label{sec:intro-methods}

A satisfying assignment identifies a single path in the search
tree of a Boolean formula \(F\). To certify that \(F\) is
unsatisfiable, it seems that we have to examine every path.
We show that the existence of an OR-compressor with polynomial output size
allows us to discard all but polynomially many of them.
Suppose that there is an exact OR-compressor for \SAT   \(C\). That is, given
a list of Boolean formulas \(F_1,\ldots,F_t\), the algorithm \(C\)
computes in polynomial time a string \(z\) whose length is
polynomial in the length of the longest formula and such that
\(z\) belongs to some fixed language \(L^*\) if and only if
at least one of the formulas is satisfiable. We make no
assumption about the complexity of deciding membership in \(L^*\).

Consider three formulas \(F_1,F_2,F_3\) at the same level of the
search tree. We would like to discard \(F_1\). One way to justify
this step would be to prove that \(F_1\) is unsatisfiable. But
this brings us back to the problem we are trying to solve.
The crucial observation here is that instead, it suffices to certify a much weaker statement:
\emph{If \(F_1\) is satisfiable, then so is at least one of
\(F_2\) and \(F_3\).}

How can we certify this implication?
We apply \(C\) to two pairs of formulas and suppose that the
two calls happen to produce the same string,
$
    C(F_1,F_2)=C(F_2,F_3).
$
If \(F_1\) were the only satisfiable formula among the three,
the first pair would have answer YES and the second pair would
have answer NO. Since the same string cannot be both inside and
outside \(L^*\), this is impossible.

We may therefore discard \(F_1\), even though it may be
satisfiable. By symmetry, we could discard \(F_3\) instead.
(The equality alone does not justify discarding both. It could
be that \(F_1\) and \(F_3\) are satisfiable and \(F_2\) is not.)
 
Of course, there is no reason why the compressor should produce
the same string on these two particular pairs of formulas.
This is where the bound on the output size comes into play.

Suppose that \(C\) outputs at most \(b\) bits whenever the
longest formula in the input list has length at most \(s\),
where \(b\) is polynomial in \(s\). Consider a list of
\(q=b+2\) formulas \(F_1,\ldots,F_q\), each of length at most \(s\).
 Imagine applying \(C\) to every nonempty sublist of this list.
There are \(2^q-1\) ways to select a nonempty sublist, whereas
there are only \(2^{b+1}-1\) binary strings of length at most \(b\).
By the pigeonhole principle, two distinct selections must produce
the same compressed output.

Let \(S,T\subseteq[q]\) be two such selections. Since \(S\ne T\),
there is an index \(i\) belonging to exactly one of them.
Suppose, without loss of generality, that \(i\in S\setminus T\).
We can safely discard the corresponding formula \(F_i\).
Indeed, if \(F_i\) were the only satisfiable formula on the list,
then the sublist selected by \(S\) would have answer YES, whereas
the sublist selected by \(T\) would have answer NO, contradicting
the equality of their compressed outputs. We say that \(S\) and
\(T\) witness a \emph{collision}.
%

The certificate simply specifies \(S\) and \(T\) by two binary
strings of length \(q\) each, indicating which formulas belong to
the corresponding sublists. To verify the collision, the verifier
makes just two calls to \(C\) and compares their outputs.
We have established the  crucial  property  for our argument: \emph{From every list of \(q\)
formulas of length at most \(s\), we can discard at least one
formula without changing the OR of the answers, and there is a
polynomial-size certificate justifying this deletion.}

We now return to the search tree of \(F\). The property above
allows us to keep the width of this tree polynomial throughout
the search.
Let \(x_1,\ldots,x_n\) be the variables of \(F\). We start with
a list containing only \(F\). In the first round, we replace \(F\)
by the two formulas obtained by setting \(x_1\) to \(0\) and \(1\),
respectively. In the second round, we branch on \(x_2\) in each
of the remaining formulas, and so on. Without pruning, after
\(j\) rounds we would have \(2^j\) formulas.

All restrictions of \(F\) have length polynomial in \(|F|\),
so we can fix a common upper bound \(s\) on their lengths and,
consequently, a common bound \(q=b+2\) for all rounds.
After each branching step, as long as the list contains at least
\(q\) formulas, we  use a
collision supplied by the certificate to discard   formulas  until fewer than \(q\) formulas remain.
The crucial invariant is that  {the reduced  list contains
a satisfiable formula if and only if \(F\) is satisfiable}.

After \(n\) rounds, each remaining formula corresponds to a
complete assignment to the variables of \(F\). There are at
most \(q-1\) such assignments. The verifier evaluates \(F\)
on each of them and accepts if all of them falsify \(F\).

Why is this a polynomial-size certificate of unsatisfiability?
Each round starts with at most \(q-1\) formulas. Branching
at most doubles their number, so at most \(q-1\) deletions
are needed in each round. Each deletion is certified by \(2q\)
bits. Thus \(2nq(q-1)\) bits suffice to describe the entire
pruning process, and the verifier can check it in polynomial time.
%

We have thus turned a polynomial-time algorithm for compressing
the OR of \SAT instances into a polynomial-time verifier for
unsatisfiability. In the proof of Fortnow and Santhanam~\cite{fs},
the verifier relies on polynomial advice containing compressed
strings known to represent NO answers. Our verifier never needs
to know whether a compressed string represents a YES- or a
NO-answer. All it needs is to compare two compressed strings
for equality. This is precisely what allows us to dispense
with advice and obtain
$
    \overline{\SAT}\in\NP$ 
    {and hence}
    $
    \NP=\coNP.
$
This proves \Cref{thm:intro-or}.

\medskip

We now turn to \Cref{thm:intro-and}. Suppose that we have
an exact AND-compressor for \CSAT. Our goal is again to
construct a polynomial-time verifier for unsatisfiability.

The pigeonhole argument works equally well for AND. The difficulty
is that a collision now certifies something quite different.
Recall that for OR, a collision allows us to discard an entry
because it cannot be the \emph{only satisfiable} formula on the
list. For AND, a collision allows us to discard an entry because
it cannot be the \emph{only unsatisfiable} circuit on the list.
But how can preserving an unsatisfiable circuit help us preserve
a satisfying assignment?

Suppose first that a circuit \(\sigma\) has a unique satisfying
assignment \(x^*\). Consider a level of the search tree of
\(\sigma\). For each branch, we would normally ask whether
it contains a satisfying assignment. The key idea is to ask
a different question:
\emph{Is there a satisfying assignment outside this branch?}

For example, suppose that \(x^*\) starts with \(01\). At the
second level of the search tree, we have four branches
corresponding to the prefixes \(00,01,10,11\). Excluding any
branch other than \(01\) leaves \(x^*\) available. Excluding
\(01\) eliminates the unique satisfying assignment.

Thus the branch we want to preserve corresponds precisely to
the \emph{only unsatisfiable} circuit on the list!
We can now use the AND-compressor to prune the search tree
in exactly the same way as in the OR case. This gives us a
verifier that accepts some certificate if the circuit is
unsatisfiable and rejects every certificate if it has exactly
one satisfying assignment.

The preceding argument breaks down as soon as two different
branches contain satisfying assignments. In this case, every
branch has a satisfying assignment outside it.
However, if a circuit has exactly \(M>0\) satisfying assignments,
there is a unique way to list \emph{all} of them in increasing
lexicographic order. Hence a circuit whose solutions are strictly
increasing \(M\)-tuples of satisfying assignments has a unique
solution.

We do not know \(M\), but if \(M\) is polynomially bounded,
we can simply try all possible values of \(M\). This is an
application of the parallel census technique of Gla{\ss}er
and Hemaspaandra~\cite{census}. Consequently, for any polynomial
bound \(r\), we can construct a verifier that distinguishes
circuits with no satisfying assignments from circuits with
between one and \(r\) satisfying assignments.

Our strategy is to reduce the space of possible assignments
by successively adding independent parity equations, as in
the isolation method of Valiant and Vazirani~\cite{vv}.
Each new equation halves the number of assignments satisfying
the equations chosen so far. After \(n\) independent equations
on \(n\) variables, only one candidate assignment remains.

There is, however, a fundamental difficulty. The equations
are supplied by the certificate. How can the verifier make
sure that a proposed equation does not eliminate all satisfying
assignments?
Here we use the same idea that worked for a unique satisfying
assignment. This time, however, \emph{we isolate an equation
that would eliminate all satisfying assignments}.

To illustrate the idea, let \(\tau\) be the current circuit.
For each parity equation \(E\), consider the circuit
\(\tau\wedge E\). Suppose that we could construct a list of
such circuits in which at most one circuit is unsatisfiable.
Then an equation eliminating all satisfying assignments would
correspond to the only NO-instance on the list. Thus, if a
collision allows us to discard \(\tau\wedge E\) from this list,
we know that \(\tau\wedge E\) is satisfiable.
In other words, \emph{a certificate that allows us to discard
a circuit from an auxiliary list allows us to add the
corresponding equation to the original circuit}.

The main technical ingredient of the AND proof is a construction
based on linear hashing that makes this idea work without knowing
the satisfying assignments. We show that, whenever the current
circuit has sufficiently many satisfying assignments, every
equation that eliminates all of them gives rise to the unique
NO-instance in most of the lists constructed for it. On the
other hand, the pigeonhole principle guarantees that some
independent equation admits collisions in sufficiently many
lists. These two properties allow us to certify the choice of
the next equation.

Now we can put the two ideas together.
The verifier never needs to know how many satisfying assignments
the current circuit has. In every round, it performs both checks.
The first check rules out the possibility that the circuit has
a small positive number of satisfying assignments. The second
ensures that, if there are many satisfying assignments, at least
one survives the addition of the new equation.

Consequently, if the original circuit is satisfiable, every
sequence of equations that passes the checks preserves at least
one satisfying assignment. If the circuit is unsatisfiable,
both checks can be passed in every round. After \(n\) rounds,
the verifier only needs to evaluate the original circuit on
the unique assignment satisfying all the chosen equations.

This brings us to  a polynomial-time verifier for
unsatisfiability of Boolean circuits, establishing
\(\overline{\CSAT}\in\NP\) and hence \(\NP=\coNP\).
This proves \Cref{thm:intro-and}.

\section{Preliminaries}\label{sec:prelim}

We write \(\mathbb N=\{0,1,\ldots\}\) and \([n]=\{1,\ldots,n\}\),
with \([0]=\varnothing\). All logarithms are to base two.
For a statement \(P\), we write \([P]=1\) if \(P\) is true and
\([P]=0\) otherwise. We use \(\poly(s)\) to denote a polynomial
in \(s\). All polynomials used as bounds are nondecreasing on
the nonnegative reals.

\paragraph{Languages, reductions, and certificates.}
For background on computational complexity, see the textbooks
by Arora and Barak~\cite{AroraBarak09},
Papadimitriou~\cite{Papadimitriou94}, and Sipser~\cite{Sipser13}.

We use the binary alphabet \(\Sigma=\bits\). We identify a
decision problem with the language \(L\subseteq\Sigma^*\) of
its YES-instances and write \(\overline L=\Sigma^*\setminus L\)
for its complement. We denote the length of a string \(x\)
by \(|x|\).
For a bit \(b\) and \(r\in\mathbb N\), the string \(b^r\)
consists of \(r\) copies of \(b\). In particular, \(b^0\) is
the empty string.

A \emph{polynomial-time many-one reduction} from \(L\) to \(L'\)
is a function \(f\) computable in deterministic polynomial time
such that \(x\in L\) if and only if \(f(x)\in L'\).

The class \(\mathsf P\) consists of the languages decidable in
deterministic polynomial time. A \emph{verifier} is a deterministic
polynomial-time algorithm \(V\) that takes an instance \(x\) and
a \emph{certificate} \(z\) as input. A language \(L\) belongs
to \(\NP\) if there are a verifier \(V\) and a polynomial \(p\)
such that, for every \(x\),
$
    x\in L$ if and only if $
    V(x,z)=1$   { for some } $z\in\bits^*$
    \text{ with } $|z|\leq p(|x|)$.
We may assume that \(V\) rejects certificates longer than
\(p(|x|)\). A language \(L\) belongs to \(\coNP\) if
\(\overline L\in\NP\).
For \(\mathcal C\in\{\NP,\coNP\}\), a language \(L\) is
\emph{\(\mathcal C\)-hard} if every language in \(\mathcal C\)
admits a polynomial-time many-one reduction to \(L\).
It is \emph{\(\mathcal C\)-complete} if it is \(\mathcal C\)-hard
and belongs to \(\mathcal C\).

\paragraph{Satisfiability.}
We use \(0\) and \(1\) for false and true, respectively.
A Boolean formula in conjunctive normal form is a conjunction
of clauses, each of which is a disjunction of literals.
A literal is a variable or its negation. A Boolean circuit is
an acyclic network of AND, OR, and NOT gates with designated
input bits and a single output bit. We write \(\top\) and \(\bot\)
for the constant circuits with outputs \(1\) and \(0\), respectively.

A formula or circuit is \emph{satisfiable} if it evaluates to
\(1\) under some assignment and \emph{unsatisfiable} otherwise.
The problem \SAT asks whether a given formula in conjunctive
normal form is satisfiable. The problem \CSAT asks the same
question for a Boolean circuit.
Both problems are \(\NP\)-complete~\cite{clrs,gj}.

We write \(n\) for the number of variables of a formula or the
number of input bits of a circuit. We count assignments to the
input bits alone, since they determine the values of all gates.
The encoding of a circuit \(\sigma\) explicitly lists its input
bits, so \(n\leq|\sigma|\). Invalid encodings are NO-instances
of the respective satisfiability problems.

Our verifiers for \(\overline{\SAT}\) and \(\overline{\CSAT}\)
must therefore accept some certificate for each unsatisfiable
formula or circuit and reject every certificate for each
satisfiable one. They accept invalid encodings directly.

\paragraph{Parameterized problems, compressions, and kernels.}
For background on parameterized complexity, see the books by
Downey and Fellows~\cite{DowneyF99,DowneyF13},
Flum and Grohe~\cite{FlumG06}, and
Cygan et al.~\cite{CyganFKLMPPS15}.
For a detailed treatment of kernelization, see the monograph
by Fomin et al.~\cite{FominLSZ19}.

A \emph{parameterized decision problem} is a set
\(Q\subseteq\bits^*\times\mathbb N\). In an instance \((x,k)\),
the integer \(k\) is the \emph{parameter}. We encode \(k\) in
binary and use an encoding of \((x,k)\) of length
\(O(|x|+\log(k+2))\). Our graph encodings explicitly list all
vertices, including isolated vertices.

A \emph{deterministic compression} of size \(p(k)\) for \(Q\)
is a deterministic polynomial-time algorithm \(K\) that maps
each instance \((x,k)\) to a binary string \(z\) such that
\[
    (x,k)\in Q \quad\Longleftrightarrow\quad z\in L^*,
    \qquad |z|\leq p(k),
\]
where \(L^*\) is a fixed target language. We impose no complexity
assumption on \(L^*\).

A \emph{deterministic kernelization} of size \(p(k)\) for \(Q\)
is a deterministic polynomial-time algorithm that maps each
instance \((x,k)\) to an instance \((x',k')\) of the same problem
such that
\[
    (x,k)\in Q \quad\Longleftrightarrow\quad (x',k')\in Q,
    \qquad |x'|+k'\leq p(k).
\]
The output \((x',k')\) is a \emph{kernel}. A compression or
kernel is \emph{polynomial} if \(p\) is a polynomial. Since
\((x',k')\) can be encoded in \(O(|x'|+\log(k'+2))\) bits,
every polynomial kernel yields a polynomial compression.

\paragraph{Lists of instances.}
Let \(B=(b_1,\ldots,b_t)\) be a nonempty ordered list of binary
strings, possibly with repetitions.
We write \(t\) for the number of entries and
\(s=\max_{i\in[t]}|b_i|\) for the length of the longest entry.
We measure the input length by \(t+\sum_{i=1}^t|b_i|\).
The term \(t\) accounts for one delimiter per entry, including
each occurrence of the empty string.

Fix a language \(L\) and a connective \(\star\in\{\vee,\wedge\}\).
We write \(\star_{i=1}^t a_i\) for the disjunction of the bits
\(a_1,\ldots,a_t\) if \(\star=\vee\) and for their conjunction
if \(\star=\wedge\). The \emph{\(\star\)-answer} to \(B\) is
\[
    \star(B)=\star_{i=1}^t[b_i\in L].
\]
Thus the OR-answer is YES if at least one entry belongs to \(L\),
and the AND-answer is YES if every entry belongs to \(L\).
For example, the list of \SAT instances \((x,\neg x)\) has
AND-answer YES. Each formula has a satisfying assignment,
although no assignment satisfies both.

\paragraph{Cross-compositions.}
We follow Bodlaender, Jansen, and Kratsch~\cite{bjk}.
See also Cygan et al.~\cite[Chapter~15]{CyganFKLMPPS15}
and Fomin et al.~\cite{FominLSZ19}.

A cross-composition may require its inputs to share some property.
For example, the disjoint union construction for \pathprob{}
in \Cref{sec:intro} uses graphs with the same number of vertices.
We formalize this requirement by an equivalence relation.

An equivalence relation \(\mathcal R\) on \(\bits^*\) is a
\emph{polynomial equivalence relation} if it satisfies the
following two conditions.
\begin{enumerate}[label=\textup{(\roman*)}]
\item Given \(x,y\in\bits^*\), we can decide whether
\(x\equiv_{\mathcal R}y\) in time polynomial in \(|x|+|y|\).
\item There is a polynomial \(e\) such that, for every
\(s\in\mathbb N\), the strings of length at most \(s\) belong
to at most \(e(s)\) equivalence classes of \(\mathcal R\).
\end{enumerate}
Strings are \emph{compatible} if they belong to the same
equivalence class of \(\mathcal R\).

A \emph{deterministic \(\star\)-cross-composition} from \(L\)
into a parameterized decision problem \(Q\) with respect to
\(\mathcal R\) is a deterministic polynomial-time algorithm
that maps each nonempty list \(B\) of compatible strings to
an instance \((x,k)\) of \(Q\) such that
$
    [(x,k)\in Q]=\star(B)$,
 $k\leq p(s+\log t)$,
 for some fixed polynomial \(p\). We say that \(L\) admits a
\(\star\)-cross-composition into \(Q\) if such an algorithm
exists for some polynomial equivalence relation \(\mathcal R\).

\paragraph{List compressors and collisions.}
An \emph{exact deterministic list compressor} from \(L\) to a
fixed language \(L^*\) for the connective  \(\star\in\{\vee,\wedge\}\) is a
deterministic polynomial-time algorithm \(C\) that maps every
nonempty list \(B\) to a binary string \(C(B)\) satisfying
\[
    [C(B)\in L^*]=\star(B).
\]
A list compressor must work even when the entries of \(B\)
belong to different equivalence classes. We bound the output
length \(|C(B)|\) in terms of \(s\) and \(t\).

The verifier can use the following consequence of exactness
without deciding membership in \(L^*\).

\begin{observation}\label[observation]{obs:samestring}
Let \(C\) be an exact deterministic list compressor for
\(\star\). For any two nonempty lists \(B_1\) and \(B_2\),
if \(C(B_1)=C(B_2)\), then \(\star(B_1)=\star(B_2)\).
\end{observation}

For \(S\subseteq[t]\), let \(B[S]\) be the sublist of \(B\)
consisting of the entries at positions in \(S\), in their
original order. We identify \(S\) with its \emph{mask}, the
\(t\)-bit string whose \(i\)-th bit is \([i\in S]\). A mask
is \emph{nonempty} if it selects at least one position.

We say that \(B\) has a \emph{collision at index \(i\)} if
there are two nonempty masks \(S,T\subseteq[t]\) such that
$
    i\in S\triangle T$
 {and}\ 
    $C(B[S])=C(B[T]),
$
where \(S\triangle T\) is the symmetric difference of \(S\)
and \(T\). Thus exactly one of the two masks selects position
\(i\), yet the two sublists have the same answer by
\Cref{obs:samestring}. For example, let \(B=(b_1,b_2,b_3)\). If
\(C(b_1,b_2)=C(b_2,b_3)\), the masks \(110\) and \(011\)
witness a collision at both indices \(1\) and \(3\).
\section{From a cross-composition to a list compressor}\label{sec:compress}

The proof of \Cref{thm:main} starts with a standard reduction.
Bodlaender, Jansen, and Kratsch~\cite{bjk} showed that a
cross-composition from \(L\) into \(Q\), together with a polynomial
compression of \(Q\), yields a \emph{weak distillation} of \(L\).
In our terminology, this is an exact list compressor whose
output length is polynomial in the length of the longest entry.
Since \(L\) is \(\NP\)-hard, we can first reduce each entry to
\(L\). This gives an OR-compressor for \SAT or an AND-compressor
for \CSAT, depending on the type of cross-composition.

At this point, the results of Fortnow and Santhanam~\cite{fs}
for OR and Drucker~\cite{drucker} for AND give
\(\NP\subseteq\coNP/\mathrm{poly}\).
Our contribution is to use the same compressors to certify
unsatisfiability \emph{without advice}, yielding \(\NP=\coNP\).
The verifiers in \Cref{sec:or,sec:and} construct lists from the
input formula or circuit and check collisions specified by the
certificate. Here we prove the counting lemma they both use.
If a list has \(t\geq b+2\) entries and every nonempty sublist
compresses to at most \(b\) bits, then at least \(t-b\) indices
admit a collision.

\medskip 
The reduction uses two elementary properties of OR and AND.
First, we can apply the same connective within groups and then
to the group answers. This lets us compose each equivalence
class separately. Second, we can delete duplicates without
changing the answer. This makes the \(\log t\) term in the
parameter bound polynomially bounded in the length of the
longest entry. We give the details here for completeness  and also  because we will use the
same construction in \Cref{sec:quant}.

\begin{lemma}[Bodlaender, Jansen, and Kratsch~\cite{bjk}]
\label[lemma]{lem:list}\label[lemma]{lem:group}
Let \(L\) be \(\NP\)-hard under deterministic polynomial-time
many-one reductions, let \(Q\) be a parameterized decision problem,
and let \(\star\in\{\vee,\wedge\}\). Suppose that \(L\) admits
a deterministic \(\star\)-cross-composition into \(Q\) and that
\(Q\) admits a deterministic polynomial compression into a fixed
language. Then for every language \(A\in\NP\) there are a fixed
language \(L^*\), an exact deterministic list compressor \(C\)
from \(A\) to \(L^*\) for \(\star\), and a polynomial \(p\) such
that \(|C(B)|\leq p(s)\) for every nonempty list \(B\) whose
longest entry has length \(s\).
\end{lemma}

\begin{proof}
Fix \(A\in\NP\) and a deterministic polynomial-time many-one
reduction \(f\) from \(A\) to \(L\), which exists by the
\(\NP\)-hardness of \(L\). Let \(r\) be a polynomial such that
\(|f(b)|\leq r(|b|)\) for every binary string \(b\).

Given \(B=(b_1,\ldots,b_t)\), put \(s=\max_{i\in[t]}|b_i|\).
Replace each \(b_i\) by \(f(b_i)\) and keep only the first
occurrence of each resulting string. This preserves the
\(\star\)-answer since \(b_i\in A\) if and only if \(f(b_i)\in L\)
and repetitions affect neither OR nor AND.

Partition the remaining strings into classes of the polynomial
equivalence relation \(\mathcal R\) used by the cross-composition.
Order the classes and the strings within each class by first
occurrence. Every string has length at most \(r(s)\), so the
definition of \(\mathcal R\) bounds the number \(m\) of nonempty
classes by a polynomial in \(r(s)\). Moreover, there are fewer
than \(2^{r(s)+1}\) distinct binary strings of length at most
\(r(s)\). Thus the number \(t_j\) of strings in each class
\(j\in[m]\) satisfies \(\log t_j<r(s)+1\).

Apply the cross-composition to each class \(j\), obtaining an
instance \((x_j,k_j)\) of \(Q\) whose answer is the
\(\star\)-answer of that class. If \(q\) is the polynomial
in the parameter bound, then
\[
    k_j\leq q\bigl(r(s)+\log t_j\bigr)
        \leq q\bigl(2r(s)+1\bigr).
\]
Let \(K\) be the compression of \(Q\) into a fixed language \(L'\)
and put \(z_j=K(x_j,k_j)\). Then \(z_j\in L'\) if and only if
\((x_j,k_j)\in Q\). The length of \(z_j\) is polynomially
bounded in \(k_j\) and hence in \(s\).

Output \(C(B)=\enc{z_1,\ldots,z_m}\) by encoding each \(z_j\)
as \(1^{|z_j|}0z_j\) and concatenating the blocks in order.
The number of ones before the first zero in each block tells us
how many bits to read next, even when \(z_j\) is empty.

Let \(L^*\) consist of the encodings of all nonempty lists
\((z_1,\ldots,z_m)\) for which \(\star_{j=1}^m[z_j\in L']=1\).
Applying the same connective within each class and then across
the classes gives
\[
    [C(B)\in L^*]
    =\star_{j=1}^m[z_j\in L']
    =\star_{i=1}^t[b_i\in A].
    \tag{1}\label{eq:interface}
\]
Since both \(m\) and \(\max_{j\in[m]}|z_j|\) are polynomially
bounded in \(s\), so is
\(|C(B)|=\sum_{j=1}^m(2|z_j|+1)\).
All steps take deterministic polynomial time in
\(t+\sum_{i=1}^t|b_i|\). In particular, we can form the classes
by pairwise equivalence tests and make one call each to the
cross-composition and to \(K\) per class.
\end{proof}

In the OR proof, a collision at any one index suffices.
In the AND proof, we need to choose a single parity equation
such that, in many different lists, there is a collision at
the index of the circuit corresponding to that equation.
To make this choice by averaging, we bound the number of
indices without a collision in each list.

Fix a list \(B\). If there is no collision at index \(i\), then
any two nonempty masks with the same compressed output agree
at \(i\). In other words, \emph{the output \(C(B[S])\) determines
whether \(i\in S\)}. How many mask bits can the output determine?

\begin{lemma}\label[lemma]{lem:collision}
Let \(C\) be an exact deterministic list compressor and let
\(B=(b_1,\ldots,b_t)\) be a nonempty list of binary strings.
Suppose that \(|C(B[S])|\leq b\) for every nonempty
\(S\subseteq[t]\), where \(b\) is a nonnegative integer.
If \(t\geq b+2\), then at most \(b\) indices of \(B\) have
no collision.
\end{lemma}

\begin{proof}
Choose any set \(I\subseteq[t]\) of \(b+1\) indices.
Since \(t\geq b+2\), we can fix \(j\in[t]\setminus I\).
Consider the masks \(S\cup\{j\}\) for all \(S\subseteq I\).
Including \(j\) ensures that every mask is nonempty, while
the \(b+1\) bits in \(I\) vary freely.

There are \(2^{b+1}\) such masks and only
\(\sum_{\ell=0}^b 2^\ell=2^{b+1}-1\) binary strings of length
at most \(b\). Hence two distinct masks give the same compressed
output. They agree outside \(I\), so they witness a collision
at some index in \(I\). Thus every set of \(b+1\) indices contains
an index with a collision, as claimed.
\end{proof}

For the compressor of \Cref{lem:list}, we may take
\(b=\lfloor p(s)\rfloor\) whenever every entry has length at
most \(s\). In particular, every such list with at least
\(p(s)+2\) entries has a collision. In \Cref{sec:and,sec:quant}
we use the fact that the bound \(b\) need only hold for the
nonempty sublists of the particular list \(B\).

The counting argument uses only the output length bound.
Exactness tells us what a collision at \(i\) certifies.
For OR, \(b_i\) cannot be the only satisfiable formula on the
list. For AND, \(b_i\) cannot be the only unsatisfiable circuit.
In either case, the two sublists would otherwise have different
answers, contradicting \Cref{obs:samestring}. The verifier can
check this certificate with just two calls to \(C\), without
deciding membership in \(L^*\).

\section{From OR-compression to certificates of unsatisfiability}\label{sec:or}

In this section we prove \Cref{thm:intro-or}, we restate it here for reader's convenience.

\introOR*

We construct a verifier for \(\overline{\SAT}\) by pruning the
standard self-reduction tree of \SAT~\cite{HemaspaandraO02}.
The certificate tells the verifier which branches it may discard.
Our goal is to keep only polynomially many nodes at each level
while ensuring that at least one satisfying assignment survives
whenever the input formula is satisfiable.

The elementary observation in \Cref{lem:orsafe} is the main
trick in the proof of \Cref{thm:intro-or}. To discard a formula,
it suffices to certify that \emph{it cannot be the only
satisfiable formula on the list}. A collision certifies exactly
this, even if the formula we discard is satisfiable.

\begin{lemma}\label[lemma]{lem:orsafe}
Let \(C\) be an exact deterministic OR-compressor for \SAT,
and let \(B=(b_1,\ldots,b_t)\) be a nonempty list of binary
strings. If \(B\) has a collision at index \(i\) with respect
to \(C\), then deleting the entry at \(i\) leaves a nonempty
list with the same OR-answer.
\end{lemma}

\begin{proof}
Let \(S,T\subseteq[t]\) witness the collision, with
\(i\in S\setminus T\) after interchanging the masks if necessary.
The nonempty sublist \(B[T]\) survives the deletion.
If \(b_i\in\SAT\), then \(B[S]\) has OR-answer YES. Since
\(C(B[S])=C(B[T])\), \Cref{obs:samestring} implies that
\(B[T]\) also has OR-answer YES. Thus whenever the deleted
entry is satisfiable, a satisfiable entry remains.
\end{proof}

Thus two masks certify the implication
\[
    b_i\in\SAT \quad\Longrightarrow\quad
    b_j\in\SAT \text{ for some } j\ne i
\]
without exhibiting a satisfying assignment for any formula.
This is essential because we need an accepting certificate
precisely when no such assignment exists.

In the Introduction, we described the search as a
branching tree in which each step fixes one more variable.
In \Cref{lem:tree}, we use the same tree with a slightly
different representation of its nodes. The verifier keeps a
list of the surviving nodes at the current level. For each node,
it records the choices along the path from the root by appending
unit clauses to the original formula \(\varphi\). For example,
the path \(x_1=0,\ x_2=1\) gives the list entry
$
    \varphi\wedge(\neg x_1)\wedge(x_2).
$
Its satisfying assignments are precisely those of \(\varphi\)
that extend these choices. Deleting the entry therefore prunes
the entire subtree rooted at this node.

By \Cref{lem:orsafe}, \emph{every} deletion certified by a
collision is safe. To keep the list short, we need to know that
\emph{some} deletion can be certified whenever the list reaches
a prescribed length \(q\). We state this condition separately
because we will use a different choice of \(q\) in
\Cref{sec:quant}.

\begin{lemma}\label[lemma]{lem:tree}
Let \(C\) be an exact deterministic OR-compressor for \SAT.
Let \(q\colon\mathbb N\to\mathbb N\) be polynomially bounded,
where \(q(s)\geq 2\) is computable in time polynomial in \(s\).
Suppose that for every \(s\), each list of \(q(s)\) CNF formulas of
length at most \(s\) has a collision with respect to \(C\).
Then \(\overline{\SAT}\in\NP\).
\end{lemma}

\begin{proof}
The verifier accepts invalid encodings, since they belong to
\(\overline{\SAT}\). Otherwise, let \(\varphi\) be the input CNF
formula and let \(x_1,\ldots,x_n\) be its variables in order of
first occurrence. Each branch adds at most one unit clause per
variable. Since \(n\leq|\varphi|\) and each variable name already
occurs in \(\varphi\), a fixed polynomial in \(|\varphi|\) bounds
the length of every formula in the tree. Let \(s\) be this bound
and put \(q=q(s)\).

\smallskip
\noindent\emph{The verifier.}
The certificate is a sequence of pairs of \(q\)-bit masks.
Starting with the list \((\varphi)\), the verifier performs
the following two steps for \(j=1,\ldots,n\).

\begin{enumerate}[label=\textup{(\roman*)}]
\item \emph{Branch.} Replace each formula \(\psi\), in order, by
\(\psi\wedge(\neg x_j)\) and \(\psi\wedge(x_j)\).
The added unit clauses set \(x_j\) to \(0\) and \(1\), respectively.

\item \emph{Prune.} While the list has at least \(q\) entries,
let \(B\) consist of its first \(q\) entries. Read the next pair
of masks \(S,T\) from the certificate. Reject if either mask is missing
or empty, if \(S=T\), or if \(C(B[S])\ne C(B[T])\).
Otherwise, delete the entry at the least index in
\(S\triangle T\). For each subsequent deletion, use the first
\(q\) entries of the current list and a fresh pair of masks.
\end{enumerate}

After the last round, the added unit clauses in each surviving
formula specify a complete assignment. For \(n=0\), this is the
empty assignment. The verifier accepts if and only if every
surviving assignment falsifies \(\varphi\) and the certificate
has been read in full.

\smallskip
\noindent\emph{Correctness.}
The invariant is that \emph{the current list contains a
satisfiable formula if and only if \(\varphi\) is satisfiable}.
It holds initially. Branching preserves it because \(\psi\) is
satisfiable if and only if at least one of its two extensions
is satisfiable. By \Cref{lem:orsafe}, each verified deletion
preserves the OR-answer of the first \(q\) entries and leaves
the remaining entries unchanged.

If \(\varphi\) is satisfiable, every certificate that passes
the deletion checks leaves at least one satisfying assignment.
The final evaluation therefore rejects.

If \(\varphi\) is unsatisfiable, we construct an accepting
certificate one pair of masks at a time. Whenever a deletion
is required, the first \(q\) formulas have length at most \(s\).
By hypothesis, they admit a collision, regardless of the earlier
deletions. We append two masks witnessing it and continue.
Every surviving assignment falsifies \(\varphi\), so the verifier
accepts.

\smallskip
\noindent\emph{Certificate length and running time.}
Each round starts with at most \(q-1\) formulas. Branching
produces at most \(2(q-1)\) formulas, so at most \(q-1\)
deletions restore the bound. Each deletion uses \(2q\)
certificate bits. Thus \(2qn(q-1)\) bits suffice for all
\(n\) rounds. Each call to \(C\) involves at most \(q\)
formulas of length at most \(s\). Since \(n\), \(q\), and
\(s\) are polynomially bounded in \(|\varphi|\), the verifier
runs in polynomial time. Thus \(\overline{\SAT}\in\NP\).
\end{proof}

\begin{proof}[Proof of \Cref{thm:intro-or}]
Let \(C\) be the assumed OR-compressor for \SAT. Choose a
polynomial \(p\) with nonnegative integer coefficients such
that \(C\) outputs at most \(p(s)\) bits on every nonempty list
of formulas of length at most \(s\). Set
$
    q(s)=p(s)+2.
$
For any list of \(q(s)\) such formulas, the same output bound
holds for every nonempty sublist. Hence \Cref{lem:collision}
guarantees a collision, and \Cref{lem:tree} gives
\(\overline{\SAT}\in\NP\).

Since \(\overline{\SAT}\) is \(\coNP\)-complete, it follows
that \(\coNP\subseteq\NP\). Taking complements gives the
reverse inclusion, and hence \(\NP=\coNP\).
\end{proof}

\section{From AND-compression to certificates of unsatisfiability}
\label{sec:and}

We proceed with the proof of \Cref{thm:intro-and}, which we restate here. 

\introAND*

The proof for AND takes more work than the proof for OR.
For the exact deterministic compressions considered here, we give
a simpler argument than Drucker's proof~\cite{drucker}, which
also covers certain randomized compressions.

Recall the key observation behind \Cref{lem:orsafe}. A collision
at an index rules out the possibility that the corresponding entry
is the only satisfiable formula on the list. For AND the roles
are reversed. \emph{A collision at an index rules out the
possibility that the corresponding circuit is the only
unsatisfiable circuit on the list.} Indeed, if it were, a sublist
containing that entry would have AND-answer NO and a nonempty
sublist omitting it would have AND-answer YES, contradicting
\Cref{obs:samestring}.

How can this observation help us preserve a satisfying assignment?
The trick is to associate each proposed restriction with a circuit
that asks whether a satisfying assignment survives the restriction.
If a restriction eliminates all satisfying assignments, we want
its circuit to be the \emph{only} unsatisfiable entry on an
auxiliary list. A collision at its index then certifies that we
may impose the restriction.

In \Cref{sec:bound}, the restriction excludes a branch of the
search tree. In \Cref{sec:tools}, it imposes a parity equation.
In the latter case a single list may fail to isolate a harmful
equation. We construct a family of lists and show that most of
them succeed whenever the circuit has many satisfying assignments.
In \Cref{sec:main_and}, we combine the two arguments without
ever counting the satisfying assignments.

Throughout this section, let \(C\) be an exact deterministic
AND-compressor for \CSAT into a fixed language \(L^*\).
Under the hypothesis of \Cref{thm:intro-and}, we may fix a
polynomial \(p\) with nonnegative integer coefficients such that
\(C\) outputs at most \(p(s)\) bits on every nonempty list of
strings of length at most \(s\).

\subsection{Circuits with few satisfying assignments}\label{sec:bound}

Suppose that \(\sigma\) has a unique satisfying assignment \(x^*\).
At any level of the search tree, exactly one branch contains
\(x^*\). Excluding this branch makes the circuit unsatisfiable,
whereas excluding any other branch leaves \(x^*\) available.
Thus, by asking whether there is a satisfying assignment
\emph{outside} each branch, we protect the branch containing
\(x^*\) from deletion.

\begin{lemma}\label{lem:promise}
Under the hypothesis of \Cref{thm:intro-and}, there is a
polynomial-time verifier with polynomial-length certificates
that accepts some certificate for every unsatisfiable circuit
and rejects every certificate for every circuit with exactly
one satisfying assignment.
\end{lemma}

\begin{proof}
Let \(\sigma\) have \(n\) input bits. For each prefix
\(a\in\bits^j\), \(1\leq j\leq n\), define
\[
    \sigma_{\ne a}(x)=\sigma(x)\wedge[x_1\cdots x_j\ne a].
\]
The additional test is a disjunction of \(j\) literals. Since
\(n\leq|\sigma|\), we can fix a polynomial bound \(s\) in
\(|\sigma|\) on the length of all these circuits. Put \(q=p(s)+2\).

The verifier follows the branching and pruning procedure of
\Cref{lem:tree}, keeping a list of prefixes. It starts with the
empty prefix. In round \(j\), it replaces each prefix \(a\) by
\(a0\) and \(a1\). While at least \(q\) prefixes remain, it takes
the first \(q\) prefixes \(a_1,\ldots,a_q\) and forms
\[
    B=(\sigma_{\ne a_1},\ldots,\sigma_{\ne a_q}).
\]
It reads two nonempty \(q\)-bit masks \(S,T\) from the certificate,
checks that \(S\ne T\) and \(C(B[S])=C(B[T])\), and deletes
\(a_i\) for the least \(i\in S\triangle T\). Each deletion uses
the current list and a fresh pair of masks. The verifier rejects
if a mask is missing or a check fails. After \(n\) rounds, it
accepts exactly when the certificate has been read in full and
\(\sigma(a)=0\) for every surviving assignment \(a\). For \(n=0\)
this tests the empty assignment.

If \(\sigma\) is unsatisfiable, \Cref{lem:collision} supplies
a collision whenever a deletion is required, since every
nonempty sublist of \(B\) compresses to at most \(p(s)\) bits.
The resulting certificate passes all checks, and all surviving
assignments falsify \(\sigma\).

If \(\sigma\) has a unique satisfying assignment \(x^*\), its
prefix survives every round. Indeed, branching extends the
surviving prefix of length \(j-1\) to the correct prefix of
length \(j\) and its sibling. Whenever the correct prefix occurs
among the first \(q\) entries, its circuit is the only unsatisfiable
entry of \(B\), since all prefixes are distinct. No collision
can therefore justify deleting it. Thus \(x^*\) survives to the
final test, and the verifier rejects.

As in the proof of \Cref{lem:tree}, each round produces at most \(2(q-1)\)
strings and requires at most \(q-1\) deletions. Thus \(2qn(q-1)\)
certificate bits suffice. Each deletion uses two calls to \(C\) on at most
\(q\) circuits of length at most \(s\). Since \(n\), \(s\), and \(q\) are
polynomially bounded in \(|\sigma|\), the verifier runs in polynomial time.
\end{proof}
 
Suppose that \(\sigma\) has \(M>0\) satisfying assignments.
There is exactly one way to list all \(M\) of them in increasing
lexicographic order. If \(M\) is polynomially bounded, we can
try every possible list length. This is the parallel census
technique of Gla{\ss}er and Hemaspaandra~\cite{census}.

\begin{lemma}\label{lem:few}
Under the hypothesis of \Cref{thm:intro-and}, there is a verifier
that, given a circuit \(\sigma\) and \(1^r\) with \(r\geq1\),
accepts some certificate if \(\sigma\) is unsatisfiable and
rejects every certificate if \(\sigma\) has between \(1\) and
\(r\) satisfying assignments. The running time and certificate
length are polynomial in \(|\sigma|+r\).
\end{lemma}

\begin{proof}
For each \(t\in[r]\), construct a circuit \(\sigma^{(t)}\)
whose inputs are \(t\) strings of \(n\) bits each, where \(n\)
is the number of input bits of \(\sigma\). Using lexicographic
order, define
\[
 \sigma^{(t)}(x^{(1)},\ldots,x^{(t)})=
 \left(\bigwedge_{i=1}^{t}\sigma(x^{(i)})\right)
 \wedge [x^{(1)}<\cdots<x^{(t)}].
\]
For \(t=1\), the last condition is vacuous. The comparisons use no
additional input bits. If \(\sigma\) has \(m\) satisfying assignments, then
\(\sigma^{(t)}\) has exactly \(\binom{m}{t}\) satisfying assignments, since
each set of \(t\) distinct satisfying assignments of \(\sigma\) has exactly
one such ordering. In particular, \(\sigma^{(t)}\) is unsatisfiable for
\(t>m\).

Let \(V\) be the verifier of \Cref{lem:promise}. The certificate for
\(\sigma\) consists of \(r\) strings \(z_1,\ldots,z_r\), encoded as in the
proof of \Cref{lem:list}. Our verifier rejects an incorrectly encoded
certificate or one in which some \(z_t\) exceeds the length bound for
\(\sigma^{(t)}\) in \Cref{lem:promise}. Otherwise, it accepts if and only if
\(V\) accepts \((\sigma^{(t)},z_t)\) for every \(t\in[r]\).

If \(\sigma\) is unsatisfiable, then every \(\sigma^{(t)}\) is
unsatisfiable. By \Cref{lem:promise}, for each \(t\in[r]\) there is a string
\(z_t\) for which \(V\) accepts. Together these strings give an accepting
certificate. If \(1\leq m\leq r\), then \(\sigma^{(m)}\) has exactly one
satisfying assignment. By \Cref{lem:promise}, \(V\) rejects
\((\sigma^{(m)},z_m)\) for every \(z_m\). Hence the verifier rejects every
certificate, regardless of the outcomes of the other checks.

Each circuit uses \(t\) copies of \(\sigma\) and \(t-1\)
comparisons of consecutive strings. Thus all \(r\) circuits can
be constructed in time polynomial in \(|\sigma|+r\). The same
bound holds for the total certificate length and running time
by \Cref{lem:promise}.
\end{proof}

\subsection{Preserving a satisfying assignment by linear hashing}\label{sec:tools}

When several branches contain satisfying assignments, every
branch has a satisfying assignment outside it. The preceding
pruning argument then gives no protection to any particular
branch. We now use parity equations, as in the isolation
argument of Valiant and Vazirani~\cite[\S2]{vv}.

We identify the assignments to the \(n\) input bits of a circuit \(\tau\)
with the vectors of \(\F^n\), where \(\F\) is the field with two elements.
For \(v,x\in\F^n\), let \(v\cdot x=\sum_{j=1}^n v_jx_j\), where the sum is
taken modulo two. For each \(v\in\F^n\), we obtain a circuit \(\tau_v\) by
adding a parity test to \(\tau\) without introducing new input bits. More
precisely,
\[
 \tau_v(x)=\tau(x)\wedge[v\cdot x=1].
\]
Suppose that we have already imposed \(i<n\) independent
equations \(\ell_j\cdot x=1\), obtaining the current circuit
\(\tau\). Each new independent equation halves the number of
assignments satisfying the equations chosen so far. We need
to certify that at least one satisfying assignment of \(\tau\)
survives whenever \(\tau\) has many such assignments.

Let \(X\) be the set of satisfying assignments of \(\tau\).
Suppose that \(\tau_\ell\) is unsatisfiable. Then
\(\ell\cdot x=0\) for all \(x\in X\). For a binary matrix \(H\)
with \(m\) independent rows, consider the \(W=2^m\) circuits
indexed by the vectors
$    v=\ell+H^\top a$,  $ a\in\F^m$.
The choice \(a=0\) gives \(\ell\). For every other choice,
$
    v\cdot x=a\cdot(Hx)$ {for all } $x\in X.
$
Exactly half the vectors in \(\F^m\) are orthogonal to a given
nonzero \(a\). Thus, if \(H(X)=\{Hx:x\in X\}\) contains more than
half of \(\F^m\), every circuit on the list except \(\tau_\ell\)
is satisfiable. The satisfying assignment may depend on \(a\).

This explains the threshold \(W/2\) in the next lemma. We need
a family of maps that we can construct without knowing \(X\)
and for which most maps meet this threshold for each large \(X\).
We obtain it by bounding how often two distinct vectors have
the same image.

\begin{lemma}\label[lemma]{cl:maps}
Let \(n\geq m\geq 1\) be integers and put \(W=2^m\). There is a
deterministic algorithm that, in time polynomial in \(n\) and \(W\),
constructs a nonempty family \((H_h)_{h\in I}\) of \(m\times n\) binary
matrices of rank \(m\) such that \(|I|=O(n^2W^2)\) and, for every
\(X\subseteq\F^n\) with \(|X|\geq 16W\),
\[
 \bigl|\{h\in I:|H_h(X)|>W/2\}\bigr|\geq \frac{59}{64}|I|.
 \tag{2}\label{eq:image}
\]
\end{lemma}

\begin{proof}
We use polynomial evaluation, multiplication and projection as in
Stinson~\cite[Theorems~3.5--3.7]{stinson02}. Let \(q=2^d\) be the least
power of two at least \(64nW\). Fix a basis of \(\mathbb F_q\) over \(\F\).
Since \(d\geq m\), we can project onto the first \(m\) coordinates in this
basis. Denote this projection by \(\pi\). Write \(x=(u,z)\), where
\(u\in\F^m\) and \(z\in\F^{n-m}\). Put
\[
 P_z(T)=\sum_{j=1}^{n-m}z_jT^{j-1}
\]
over \(\mathbb F_q\), with the empty sum equal to zero. Let \(I=\mathbb
F_q^2\). For \(h=(a,c)\in I\), define
\[
 H_hx=u+\pi\bigl(cP_z(a)\bigr).
\]
For fixed \(a\) and \(c\), this map is linear over \(\F\). Since
\(H_h(u,0)=u\), the first \(m\) columns of \(H_h\) form the identity matrix.
Hence \(\rank H_h=m\) for every \(h\in I\).

To construct \(\mathbb F_q\), we enumerate the monic binary polynomials of
degree \(d\) and test each for divisibility by all monic binary polynomials
of degrees \(1,\ldots,\lfloor d/2\rfloor\). An irreducible polynomial of
degree \(d\) exists~\cite[Theorem~19.12]{shoup}. We perform arithmetic
modulo the first such polynomial and use the basis given by the powers of
\(T\) of degrees \(0,\ldots,d-1\). The search takes time polynomial in
\(q\). Evaluating each map on the \(n\) unit vectors gives its matrix. Since
\(q<128nW\), the construction takes time polynomial in \(n\) and \(W\), and
\(|I|=q^2=O(n^2W^2)\). Different indices may give the same matrix. We count
indices throughout the proof.

Fix distinct \(x=(u,z)\) and \(x'=(u',z')\) in \(\F^n\). If \(z=z'\), then
\(H_hx\ne H_hx'\) for every \(h\in I\). Otherwise, \(P_z-P_{z'}\) is a
nonzero polynomial of degree less than \(n\), so it has fewer than \(n\)
roots~\cite[Theorem~7.14]{shoup}. For each \(a\) that is not a root,
multiplication by \(P_z(a)-P_{z'}(a)\) permutes \(\mathbb F_q\). Since each
vector of \(\F^m\) has \(q/W\) preimages under \(\pi\), exactly \(q/W\)
choices of \(c\) satisfy
\[
 \pi\bigl(c(P_z(a)-P_{z'}(a))\bigr)=u'-u.
\]
Counting at most \(q\) choices of \(c\) for each root, we obtain
\[
 \frac{|\{h\in I:H_hx=H_hx'\}|}{|I|}
 \leq \frac{n}{q}+\frac{1}{W}\leq \frac{65}{64W}.
 \tag{3}\label{eq:pair}
\]

Let \(X\subseteq\F^n\) and \(M=|X|\geq16W\). For each \(h\in I\), let
\(Z_h\) be the number of ordered pairs \((x,x')\in X\times X\) such that
\(H_hx=H_hx'\). Counting the \(M\) pairs with \(x=x'\) separately and
applying~\eqref{eq:pair} to the other pairs, as
in~\cite[Lemma~7.1]{stinson02}, we obtain
\[
 \frac{1}{|I|}\sum_{h\in I} Z_h
 \leq M+\frac{65M(M-1)}{64W}
 \leq \left(1+\frac{5}{64}\right)\frac{M^2}{W}.
\]
Fix \(h\in I\). For each \(y\in H_h(X)\), let \(m_y=|\{x\in X:H_hx=y\}|\).
By the Cauchy--Schwarz inequality,
\[
 M^2=\left(\sum_{y\in H_h(X)}m_y\right)^2
 \leq |H_h(X)|\sum_{y\in H_h(X)}m_y^2=|H_h(X)|Z_h.
\]
Hence \(Z_h\geq M^2/W\) for every \(h\in I\), and \(Z_h\geq 2M^2/W\)
whenever \(|H_h(X)|\leq W/2\). If \(J\) is the set of indices for which
\(|H_h(X)|\leq W/2\), then
\[
 \left(1+\frac{|J|}{|I|}\right)\frac{M^2}{W}
 \leq \frac{1}{|I|}\sum_{h\in I}Z_h
 \leq \left(1+\frac{5}{64}\right)\frac{M^2}{W}.
\]
Thus \(|J|\leq 5|I|/64\), proving~\eqref{eq:image}.
\end{proof}

\paragraph{Certifying the next equation.}
Fix a circuit \(\tau\) with \(n\) input bits and an integer \(m\) with
\(1\leq m\leq n\). Put \(W=2^m\) and let \((H_h)_{h\in I}\) be the family
given by \Cref{cl:maps}. For \(h\in I\) and \(u\in\F^n\), put
\[
 U_h(u)=u+\row(H_h)=\{u+H_h^\top a:a\in\F^m\},
\]
where \(\row(H_h)\) is the subspace spanned by the rows of \(H_h\). Since
\(\rank H_h=m\), the set \(U_h(u)\) has exactly \(W\) elements. Let
\(B_h(u)\) be the list of the circuits \(\tau_v\) for \(v\in U_h(u)\), in
lexicographic order of the vectors \(v\). We refer to the position of
\(\tau_v\) in this order as the index of \(v\). In particular, \(u\) has an
index in \(B_h(u)\), since \(u\in U_h(u)\).

For the next equation \(\ell\cdot x=1\), we require that
\[
 \bigl|\{h\in I:B_h(\ell)\text{ has a collision at the index of }\ell\}\bigr|
 \geq 3|I|/4.
 \tag{4}\label{eq:collisions}
\]

The same lists serve two purposes. For a fixed \(h\), the
cosets of \(\row(H_h)\) partition the possible coefficient
vectors. By \Cref{lem:collision}, almost every position in
each list admits a collision. Averaging over \(h\) will therefore
give an independent vector that passes the test. Conversely,
if an equation eliminates all solutions of a circuit with many
solutions, \Cref{cl:maps} makes its circuit the unique
unsatisfiable entry in most lists, so the test must fail.

\begin{lemma}\label[lemma]{cl:cut}
Let \(\ell_1,\ldots,\ell_i\) be linearly independent vectors of \(\F^n\),
where \(0\leq i<n\). Let \(b\) be a nonnegative integer such that
\(W\geq16(b+1)\) and \(|C(B_h(u)[S])|\leq b\) for every \(h\in I\),
\(u\in\F^n\), and nonempty mask \(S\subseteq[W]\). Then the following hold.
\begin{enumerate}[label=\textup{(\roman*)}]
\item There is a vector \(\ell\) that satisfies~\eqref{eq:collisions} and
lies outside the span of \(\ell_1,\ldots,\ell_i\).
\item If \(\ell\) satisfies~\eqref{eq:collisions} and \(\tau\) has at least
\(16W\) satisfying assignments, then \(\tau_\ell\) is satisfiable.
\end{enumerate}
\end{lemma}

\begin{proof}
To prove (i), fix \(h\in I\). If \(v\in U_h(u)\), then \(v-u\in\row(H_h)\),
and hence \(U_h(v)=U_h(u)\). Thus the distinct sets \(U_h(u)\) partition
\(\F^n\) into \(2^n/W\) sets of size \(W\). Moreover, \(B_h(v)=B_h(u)\) for
every \(v\in U_h(u)\), since the order of the entries depends only on the
set \(U_h(u)\).

Since \(W\geq b+2\) and \(|C(B_h(u)[S])|\leq b\) for every nonempty
\(S\subseteq[W]\), at most \(b\) indices of each such list have no
collision, by \Cref{lem:collision}. Consequently, for this \(h\), there are
at most \(2^n b/W\) vectors \(u\in\F^n\) for which \(B_h(u)\) has no
collision at the index of \(u\).

Let \(P\) be the set of vectors outside the span of
\(\ell_1,\ldots,\ell_i\). Since \(i<n\), we have \(|P|=2^n-2^i\geq2^{n-1}\).
Summing the preceding bound over \(h\in I\), we obtain at most
\[
 |I|\frac{2^n b}{W}\leq |I||P|\frac{2b}{W}<\frac{|I||P|}{8}
\]
pairs \((u,h)\in P\times I\) for which \(B_h(u)\) has no collision at the
index of \(u\). By averaging, there is an \(\ell\in P\) for which fewer than
\(|I|/8\) indices \(h\) have this property. Thus \(B_h(\ell)\) has a
collision at the index of \(\ell\) for more than \(7|I|/8\) indices \(h\),
proving (i).

To prove (ii), let \(X\) be the set of satisfying assignments of \(\tau\),
where \(|X|\geq16W\). Fix any \(\ell\) satisfying~\eqref{eq:collisions}.
By~\eqref{eq:image}, at most \(5|I|/64\) indices \(h\) satisfy
\(|H_h(X)|\leq W/2\). Since \(3|I|/4>5|I|/64\), there is an \(h\in I\) such
that \(|H_h(X)|>W/2\) and \(B_h(\ell)\) has a collision at the index of
\(\ell\).

Suppose, for a contradiction, that \(\tau_\ell\) is unsatisfiable. Then
\(\ell\cdot x=0\) for every \(x\in X\). Consider any \(v\in
U_h(\ell)\setminus\{\ell\}\). We have \(v=\ell+H_h^\top a\) for some nonzero
\(a\in\F^m\). Thus, for every \(x\in X\),
\[
 v\cdot x=\ell\cdot x+(H_h^\top a)\cdot x=a\cdot(H_hx).
\]
Exactly \(W/2\) vectors \(y\in\F^m\) satisfy \(a\cdot y=0\), since changing
a coordinate \(j\) with \(a_j=1\) interchanges the two values of \(a\cdot
y\). As \(|H_h(X)|>W/2\), there is an \(x\in X\) with \(a\cdot(H_hx)=1\).
This \(x\) satisfies \(\tau_v\) and may depend on \(v\).

It follows that \(\tau_\ell\) is the only unsatisfiable entry of
\(B_h(\ell)\). For any two nonempty masks that differ at the index of
\(\ell\), the sublist containing this entry has AND-answer NO and the other
has AND-answer YES. By \Cref{obs:samestring}, the two outputs of \(C\) are
distinct. This contradicts the choice of \(h\) and proves (ii).
\end{proof}

To verify~\eqref{eq:collisions}, it suffices to give \(\lceil3|I|/4\rceil\)
distinct indices \(h\in I\) and, for each of them, two nonempty \(W\)-bit
masks \(S,T\) witnessing a collision at the index of \(\ell\). For each
given \(h\), the verifier enumerates the \(W\) vectors \(\ell+H_h^\top a\)
for \(a\in\F^m\), sorts them, and constructs \(B_h(\ell)\). It checks that
both masks are nonempty, that the index of \(\ell\) belongs to \(S\triangle
T\), and that \(C(B_h(\ell)[S])=C(B_h(\ell)[T])\). These checks take time
polynomial in \(|\tau|\) and \(W\). In particular, the verifier need not
enumerate the vectors outside the span of \(\ell_1,\ldots,\ell_i\) or
determine the number of satisfying assignments of \(\tau\).

\subsection{Combining the two checks}\label{sec:main_and}

The verifier never needs to determine which of the two arguments
applies. It performs both checks in every round. If the first
check passes, the current circuit either is unsatisfiable or
has more than \(r\) satisfying assignments. We choose \(r\) so
that in the latter case the second check guarantees that the
proposed equation preserves at least one satisfying assignment.

\begin{proof}[Proof of \Cref{thm:intro-and}]
We construct a verifier \(V\) for \(\overline{\CSAT}\). If the input is not
a valid encoding of a circuit, \(V\) accepts. Otherwise, let \(\sigma\) be
the input circuit with \(n\) input bits \(x_1,\ldots,x_n\). The verifier
successively adds equations \(\ell_j\cdot x=1\) over \(\F\), where
\(x=(x_1,\ldots,x_n)\). After adding \(i\) equations, the current circuit is
\[
 \sigma_i(x)=\sigma(x)\wedge\bigwedge_{j=1}^i[\ell_j\cdot x=1].
\]
In particular, \(\sigma_0=\sigma\). We keep the input bits of \(\sigma\) and
implement each parity test by \(O(n)\) gates. Since \(n\leq|\sigma|\), we
can fix a polynomial with nonnegative integer coefficients whose value \(s\)
at \(|\sigma|\) bounds the length of every \(\sigma_i\) for \(0\leq i\leq
n\), even if the vectors are linearly dependent.

Put \(b=p(s)\), let \(W=2^m\) be the least power of two at least
\(16(b+1)\), and put \(r=16W\). Since \(W<32(b+1)\), both \(W\) and \(r\)
are polynomially bounded in \(|\sigma|\). If \(2^n\leq r\), the verifier
evaluates \(\sigma\) on every assignment and accepts exactly when the
certificate is empty and all evaluations give \(0\). This also covers
\(n=0\). Suppose that \(2^n>r\). Then \(n>m\), and \(V\) constructs the
family \((H_h)_{h\in I}\) of \Cref{cl:maps}.

For \(i=0,\ldots,n-1\), the verifier performs the following two checks on \(\tau=\sigma_i\).
\begin{enumerate}[label=\textup{(\roman*)}]
\item \emph{Check for few satisfying assignments.}
Run the verifier of \Cref{lem:few} on \(\tau\) and \(1^r\)
with the corresponding part of the certificate. Require it to accept.
\item \emph{Check the proposed equation.}
Read an \(n\)-bit vector \(\ell\) and check by Gaussian elimination that
\(\ell\) is outside the span of \(\ell_1,\ldots,\ell_i\), which is \(\{0\}\)
for \(i=0\). Then read \(\lceil3|I|/4\rceil\) distinct indices \(h\in I\)
and two masks for each of them, and verify~\eqref{eq:collisions} as
described in \Cref{sec:tools}.
\end{enumerate}
The verifier rejects if any check fails or if any part of the certificate is
missing, incorrectly encoded, or too long. We encode the strings of variable
length as in the proof of \Cref{lem:list}. If both checks pass, \(V\) sets
\(\ell_{i+1}=\ell\) and adds the equation \(\ell_{i+1}\cdot x=1\), obtaining
\(\sigma_{i+1}=\tau_\ell\). After \(n\) rounds, the vectors
\(\ell_1,\ldots,\ell_n\) are linearly independent. Hence the system of the
\(n\) equations has a unique solution \(x^*\), which \(V\) finds by Gaussian
elimination. The verifier accepts if and only if the certificate has been
read in full and \(\sigma(x^*)=0\).

Observe that in every round each entry \(\tau_v\) of a list in the second
check is obtained from \(\sigma\) by adding at most \(n\) equations. Hence
its length is at most \(s\), and the output of \(C\) on every nonempty
sublist has length at most \(p(s)=b\). Thus \Cref{cl:cut} applies in every
round.

\smallskip
\noindent\emph{Completeness.}
Suppose first that \(\sigma\) is unsatisfiable. Then every \(\sigma_i\) is
unsatisfiable, so by \Cref{lem:few} there is a certificate passing the first
check. By \Cref{cl:cut}\textup{(i)}, some \(\ell\) outside the span of the
previously chosen vectors satisfies~\eqref{eq:collisions}. We supply this
\(\ell\) and the corresponding indices and masks for the second check. We
can do this in each of the \(n\) rounds. Since \(\sigma(x^*)=0\), the
resulting certificate makes \(V\) accept.

\smallskip
\noindent\emph{Soundness.}
Suppose that \(\sigma\) is satisfiable. We show by induction that
\(\sigma_i\) remains satisfiable after every completed round.
This holds for \(i=0\). If \(\sigma_i\) is satisfiable and the
first check passes, \Cref{lem:few} implies that \(\sigma_i\)
has more than \(r=16W\) satisfying assignments. By
\Cref{cl:cut}\textup{(ii)}, every vector passing the second check
therefore gives a satisfiable circuit \(\sigma_{i+1}\).
Consequently, if the verifier reaches the final test, then
\(\sigma_n\) is satisfiable. Its only possible satisfying assignment
is \(x^*\), so \(\sigma(x^*)=1\) and the verifier rejects.

\smallskip
\noindent\emph{Certificate length and running time.}
The proof of \Cref{lem:few} gives bounds polynomial in \(|\tau|+r\) for the
first check, since it uses \(r\) circuits \(\tau^{(t)}\), each of length
polynomial in \(|\tau|+t\). The bound \(s\) used to choose \(W\) concerns
only the circuits obtained by adding parity equations to \(\sigma\). For
each \(\tau^{(t)}\), the verifier of \Cref{lem:promise} chooses its list
length using the bound for the circuits \((\tau^{(t)})_{\ne a}\). The second
check uses \(n\) bits for \(\ell\) and \(O(|I|(\log |I|+W))\) bits for the
indices and masks. By \Cref{cl:maps}, \(|I|=O(n^2W^2)\). Each call to \(C\)
in this check has at most \(W\) entries of length at most \(s\). Thus the
certificate length and the running time over all \(n\) rounds are
polynomially bounded in \(|\sigma|\).

Thus \(\overline{\CSAT}\in\NP\). Since \(\overline{\CSAT}\)
is \(\coNP\)-complete, we obtain \(\coNP\subseteq\NP\).
Taking complements gives the reverse inclusion, and hence
\(\NP=\coNP\).
\end{proof}

\section{Kernelization lower bounds from cross-composition}\label{sec:main}

The proofs of \Cref{thm:intro-or,thm:intro-and} use only the
properties of the list compressor. We can therefore apply them
to the compressors obtained by the standard construction of
Bodlaender, Jansen, and Kratsch~\cite{bjk}. In particular, the
existing cross-compositions yield lower bounds under the weaker
assumption \(\NP\ne\coNP\) without any change to the constructions.

\main*

\begin{proof}
Suppose that \(Q\) admits a deterministic polynomial compression
into a fixed language. If \(L\) admits an OR-cross-composition
into \(Q\), apply \Cref{lem:list} with \(A=\SAT\) and
\(\star=\vee\). This gives an exact deterministic OR-compressor
for \SAT whose output length is polynomial in the length of the
longest input. Hence \(\NP=\coNP\) by \Cref{thm:intro-or}.

If \(L\) admits an AND-cross-composition into \(Q\), apply
\Cref{lem:list} with \(A=\CSAT\) and \(\star=\wedge\).
The resulting AND-compressor for \CSAT satisfies the hypotheses
of \Cref{thm:intro-and}, again giving \(\NP=\coNP\).
The last assertion follows because every deterministic polynomial
kernel yields a deterministic polynomial compression.
\end{proof}

An immediate consequence of \Cref{thm:main} is that the existing
kernelization lower bounds obtained via deterministic OR- and
AND-cross-compositions hold under the weaker assumption
\(\NP\ne\coNP\). The same applies to lower bounds obtained from
such compositions via polynomial parameter
transformations~\cite{BTY11}, since the existence of a polynomial
compression is preserved under these transformations in the
reverse direction.

Combining \Cref{thm:main} with known OR- and AND-cross-compositions
and polynomial parameter transformations, we obtain the following
corollary. We restrict ourselves to a selection of fundamental
problems. For the corresponding constructions, see
Bodlaender et al.~\cite{bdfh},
Bodlaender, Jansen, and Kratsch~\cite{bjk},
Bodlaender, Thomass{\'e}, and Yeo~\cite{BTY11},
Cygan et al.~\cite{CKPPW14},
Gomes and Sau~\cite{GS19},
Kratsch and Le~\cite{KL26},
and the textbooks by Cygan et
al.~\cite{CyganFKLMPPS15}
and Fomin et al.~\cite{FominLSZ19}.

\begin{corollary}\label{cor:list}
Unless \(\NP=\coNP\), none of the following problems admits
a deterministic polynomial compression or a deterministic
polynomial kernel for the indicated parameter.
\begin{enumerate}[label=\textup{(\roman*)}]
\item\label{item:path} \pathprob, parameterized by the requested number
\(k\) of vertices on the path.
\item\label{item:coloring} \colprob, parameterized by the order of a
largest connected component of the input graph.
\item\label{item:widths} \textnormal{\textsc{Treewidth}}, \textnormal{\textsc{Pathwidth}},
\textnormal{\textsc{Cutwidth}}, and \textnormal{\textsc{Rank-Width}}, each
parameterized by the width bound \(k\).
\item \clq, \textnormal{\textsc{Chromatic Number}},
\textnormal{\textsc{Weighted Feedback Vertex Set}} and
\textnormal{\textsc{Weighted Odd Cycle Transversal}}, each parameterized
by the size of a given vertex cover.
\item \textnormal{\textsc{Vertex Cover}}, \textnormal{\textsc{Independent
Set}}, \textnormal{\textsc{Vertex Partition into Cliques}},
\textnormal{\textsc{Feedback Vertex Set}} and \textnormal{\textsc{Odd
Cycle Transversal}}, each parameterized by the size of a given set
\(X\subseteq V(G)\) such that \(G-X\) is a clique.
\item \textnormal{\textsc{Connected Vertex Cover}},
\textnormal{\textsc{Capacitated Vertex Cover}} and
\textnormal{\textsc{Connected Feedback Vertex Set}}, each parameterized by
the upper bound \(k\) on the solution size.
\item \textnormal{\textsc{Edge Clique Cover}}, parameterized by the upper
bound \(k\) on the number of cliques.
\item \textnormal{\textsc{Max Leaf Subtree}} on possibly disconnected
graphs, parameterized by the required minimum number \(k\) of leaves.
\item \textnormal{\textsc{Vertex-Disjoint Paths}}, parameterized by the
number of prescribed terminal pairs.
\item \textnormal{\textsc{Path Packing}}, parameterized by \(k\), where we
ask for \(k\) vertex-disjoint paths on \(k\) vertices each.
\item \textnormal{\textsc{Cycle Packing}}, parameterized by the required
minimum number \(k\) of vertex-disjoint cycles.
\item \(s\)\textnormal{-\textsc{Way Cut}}, parameterized by the upper
bound \(k\) on the number of edges to delete, where the goal is to obtain
at least \(s\) connected components and \(s\) is part of the input.
\item \textnormal{\textsc{Directed Edge Multiway Cut}} and
\textnormal{\textsc{Directed Vertex Multiway Cut}} with two
terminals, each parameterized by the upper bound \(k\) on the
number of arcs or nonterminal vertices to delete, respectively.
\item \textnormal{\textsc{Edge Multicut}} and
\textnormal{\textsc{Vertex Multicut}}, each parameterized by
the upper bound \(k\) on the size of the cutset.
\item \textnormal{\textsc{Colorful Graph Motif}}, parameterized by the
number of colors in the motif.
\item \textnormal{\textsc{Steiner Tree}}, parameterized by the upper bound
on the number of edges in the tree or by the number of terminals.
\item \textnormal{\textsc{Red-Blue Dominating Set}}, parameterized by the
number of blue vertices, where, given an integer \(\ell\), we ask whether
some set of at most \(\ell\) red vertices dominates all blue vertices.
\item \textnormal{\textsc{Colored Red-Blue Dominating Set}}, parameterized
by the number of blue vertices plus the number of color classes of the red
vertices, where exactly one red vertex of each color must be selected to
dominate all blue vertices.
\item \textnormal{\textsc{Set Splitting}} and \textnormal{\textsc{Set
Packing}}, each parameterized by the size of the universe.
\item \textnormal{\textsc{Set Cover}} and \textnormal{\textsc{Hitting
Set}}, each parameterized by the size of the universe or by the number of
sets in the input family.
\item \textnormal{\SAT}, parameterized by the number of variables.
\item \textnormal{\textsc{Disjoint Factors}}, parameterized by the size of
the alphabet.
\item\label{item:dcut} \(d\)\textnormal{-\textsc{Cut}} for every
fixed \(d\geq1\), parameterized by the upper bound \(k\) on the
number of crossing edges. We seek a partition into two nonempty
parts such that every vertex has at most \(d\) neighbors in the
other part. For \(d=1\), this is \textnormal{\textsc{Matching Cut}}.
\item\label{item:stable} \textnormal{\textsc{Stable Cutset}},
parameterized by the upper bound \(k\) on the size of the
independent set whose deletion disconnects the graph, or, for
the version without a size bound, by the width of a given tree
decomposition.
\end{enumerate}
\end{corollary}
 
\section{Quantitative lower bounds}\label{sec:quant}

How short must the output of a list compressor be for our proofs
to work? In \Cref{sec:or,sec:and}, we assumed that the output
length was independent of the number of entries. The verifiers
use a weaker property. Given a bound \(s\) on the length of each
entry, we need \emph{one polynomially bounded list length \(q\)
for which every nonempty sublist compresses to at most \(q/32\)
bits}. The constant \(1/32\) suffices for both proofs.

This observation connects the two exponents in \Cref{thm:intro-quant}.
If a cross-composition produces a parameter of order \(t^{1/d}\)
and a compression raises the parameter to the power \(d-\varepsilon\),
the resulting dependence on \(t\) is \(t^{1-\varepsilon/d}\).
Since this grows more slowly than \(t\), we can choose a list
long enough for the collision argument and still keep its length
polynomial in \(s\).

We restate here the main theorem of this section.

\introQuant*

\subsection{Sublinear list compression}

Drucker's theorem~\cite{drucker}, in the formulation of
Dell~\cite{dell}, gives \(\NP\subseteq\coNP/\mathrm{poly}\)
under the hypotheses below. For exact deterministic compression,
we obtain \(\NP=\coNP\).

\begin{lemma}\label[lemma]{lem:sublinear}
Let \(A=\SAT\) and \(\star=\vee\), or let \(A=\CSAT\) and
\(\star=\wedge\). Suppose that \(C\) is an exact deterministic
list compressor from \(A\) to a fixed language \(L^*\) for
\(\star\). If there are a polynomial \(p\) and a constant
\(0<\delta<1\) such that
$
    |C(B)|\leq t^{1-\delta}p(s)
$
for every nonempty list \(B\) of \(t\) strings of maximum
length \(s\), then \(\NP=\coNP\).
\end{lemma}

\begin{proof}
We may assume that \(p\) has nonnegative integer coefficients
and \(p(0)\geq1\). Fix an integer \(c\geq1/\delta\) and let
\(q(s)\) be the least power of two at least \((32p(s))^c\).
Then \(q(s)<2(32p(s))^c\), so \(q(s)\) is polynomially bounded
in \(s\) and computable in time polynomial in \(s\).

Put \(q=q(s)\). For any list \(B\) of \(q\) strings of length
at most \(s\) and any nonempty \(S\subseteq[q]\), we have
\[
    |C(B[S])|\leq |S|^{1-\delta}p(s)
    \leq q^{1-\delta}p(s)\leq q/32,
    \tag{5}\label{eq:localbound}
\]
where the last inequality follows from \(q^\delta\geq32p(s)\).
Thus \(b=q/32\) is an integer and \(q\geq16(b+1)\).
By \Cref{lem:collision}, at most \(b\) indices of \(B\)
have no collision.

\smallskip
\noindent\emph{OR.}
Every such list has a collision. Hence \Cref{lem:tree} applies
directly with this choice of \(q(s)\), giving
\(\overline{\SAT}\in\NP\).

\smallskip
\noindent\emph{AND.}
We use the verifier from the proof of \Cref{thm:intro-and}.
It uses lists twice, first to prune the search trees of the
tuple circuits and again to certify a parity equation. The
circuits in these two checks can have very different lengths.
We therefore choose the two list lengths separately.

Let \(\sigma\) have \(n\) input bits. As in the proof of
\Cref{thm:intro-and}, let \(s\) be a polynomial bound in
\(|\sigma|\) on the length of every circuit obtained by adding
at most \(n\) parity equations to \(\sigma\). Set
\[
    W=q(s)=2^m,\qquad b=W/32,\qquad r=16W.
\]
If \(2^n\leq r\), evaluate \(\sigma\) on all assignments.
Otherwise \(n>m\), so we can construct the family of matrices
from \Cref{cl:maps}.

Consider a round with current circuit \(\tau=\sigma_i\), where
\(i<n\). Each entry of every list \(B_h(u)\) used to certify
the next equation is obtained from \(\sigma\) by adding
\(i+1\leq n\) equations. Thus \eqref{eq:localbound} bounds
the output on every nonempty sublist by \(b\). Since
\(W\geq16(b+1)\), both conclusions of \Cref{cl:cut} hold.

For the other check, consider the tuple circuits \(\tau^{(j)}\)
from the proof of \Cref{lem:few}, for \(j\in[r]\). The bound
\(s\) need not apply to these circuits. Let \(s_j\) bound the
length of every circuit \((\tau^{(j)})_{\ne a}\) obtained by
excluding a prefix \(a\). We can take \(s_j\) to be a fixed
polynomial in \(s+j\), since the tuple circuit uses \(j\) copies
of \(\tau\) and the prefix test uses at most \(jn\) literals.
Run the verifier from the proof of \Cref{lem:promise} with list
length \(q(s_j)\). By \eqref{eq:localbound}, a collision exists
whenever a deletion is needed. Exactness still protects the
prefix of a unique satisfying assignment. Thus the argument
of \Cref{lem:few} applies unchanged.

Consequently, if \(\tau\) is unsatisfiable, both checks can
pass. If \(\tau\) is satisfiable and the first check passes,
then \(\tau\) has more than \(r=16W\) satisfying assignments.
By \Cref{cl:cut}\textup{(ii)}, every equation passing the
second check preserves at least one of them. The final test
is therefore correct by the same invariant as in the proof
of \Cref{thm:intro-and}.

The order in which we chose the bounds matters. The length
bound \(s\) alone determines \(W\) and hence the number \(r\)
of tuple circuits. Only then do we choose the list lengths
\(q(s_j)\) for these circuits. All these quantities are
polynomially bounded in \(|\sigma|\), so the certificate length
and running time remain polynomial. This gives
\(\overline{\CSAT}\in\NP\).

In either case, the complement of an \(\NP\)-complete language
belongs to \(\NP\), and hence \(\NP=\coNP\).
\end{proof}

\subsection{From the parameter bound to the compression exponent}

We follow the approach of Dell and van Melkebeek~\cite{dvm},
Hermelin and Wu~\cite{hw}, and Bodlaender, Jansen, and
Kratsch~\cite{bjk}. The factor \(t^\eta\) allowed in the
parameter bound costs us part of the saving in the exponent.
We choose \(\eta\) so that half of the saving remains.

\begin{proof}[Proof of \Cref{thm:intro-quant}]
Let \(A=\SAT\) in the OR case and \(A=\CSAT\) in the AND case.
Apply the construction from the proof of \Cref{lem:list} to a
list \(B\) of \(t\) strings of maximum length \(s\). The
construction still runs in deterministic polynomial time and
satisfies~\eqref{eq:interface}. Only the output length estimate
changes.

After reduction to \(L\) and removal of duplicates, we have
\(m\) nonempty equivalence classes, where \(m\) is polynomially
bounded in \(s\). Class \(j\) contains \(t_j\leq t\) strings
of length at most \(r(s)\) for a fixed polynomial \(r\). Put
\[
    \eta=\frac{\varepsilon}{2d(d-\varepsilon)}
    \]
   {and}
    \[
    \delta=\frac{\varepsilon}{2d}.
\]
Then \((1/d+\eta)(d-\varepsilon)=1-\delta\).
Increasing \(p\) if necessary, assume that \(p(0)\geq1\).
The parameter \(k_j\) produced for class \(j\) satisfies
$
    k_j+1\leq(c_\eta+1)t_j^{1/d+\eta}p(r(s)).
$
Thus the compressed string \(z_j\) for this class satisfies
$
    |z_j|\leq c(k_j+1)^{d-\varepsilon}
    \leq t_j^{1-\delta}p_1(s)
$
for a constant \(c\) and a polynomial \(p_1\).
Encoding the strings as in \Cref{lem:list} gives
\[
    |C(B)|=\sum_{j=1}^m(2|z_j|+1)
    \leq m(2p_1(s)+1)t^{1-\delta}
    \leq t^{1-\delta}p_2(s)
\]
for a polynomial \(p_2\). Now \Cref{lem:sublinear} gives
\(\NP=\coNP\).
\end{proof}

\subsection{Applications to covering, satisfiability, and packing}

The following applications use known deterministic OR-compositions.
The exponents are the same as in the earlier lower bounds.
Here each bound holds under the weaker assumption \(\NP\ne\coNP\).

In \(d\)-\textsc{Hitting Set}, we ask whether at most \(k\)
elements of a universe meet every set in a given family of sets
of size at most \(d\). When every set has size two, this is
\textsc{Vertex Cover}. The construction of Dell and van Melkebeek~\cite[proof of
Theorem~2]{dvm} combined with \Cref{thm:intro-quant}  implies the following corollary. 

\begin{corollary}\label[corollary]{cor:vc-hitting}
Unless \(\NP=\coNP\), the following hold when \(k\) is the
upper bound on the solution size.
\begin{enumerate}[label=\textup{(\roman*)}]
\item For every constant \(0<\varepsilon<2\),
\textnormal{\textsc{Vertex Cover}} admits no deterministic
compression of \(O((k+1)^{2-\varepsilon})\) bits and no
deterministic kernel with \(O((k+1)^{2-\varepsilon})\) edges.
\item For every fixed integer \(d\geq2\) and constant
\(0<\varepsilon<d\), \(d\)\textnormal{-\textsc{Hitting Set}}
admits no deterministic compression of
\(O((k+1)^{d-\varepsilon})\) bits and no deterministic kernel
with \(O((k+1)^{d-\varepsilon})\) sets. This holds even for
sets of size exactly \(d\).
\end{enumerate}
\end{corollary}
 
The same construction also yields the sparsification bound
of Dell and van Melkebeek~\cite{dvm} under our assumption.

\begin{corollary}\label[corollary]{cor:quant-sat}
Unless \(\NP=\coNP\), for every fixed integer \(d\geq3\) and
constant \(0<\varepsilon<d\), \(d\)\textnormal{-CNF-\SAT}
parameterized by the number \(n\) of variables admits no
deterministic compression of \(O((n+1)^{d-\varepsilon})\) bits.
\end{corollary}

In \(d\)-\textsc{Set Matching}, we seek \(k\) pairwise disjoint
sets of size \(d\). In \(H\)-\textsc{Packing}, we seek \(k\)
vertex-disjoint copies of a fixed graph \(H\) as subgraphs.
An \(H\)-factor is such a packing covering every vertex. By pipelining  \Cref{thm:intro-quant} 
with reductions of Dell and Marx~\cite{DMpacking}, we obtain the following corollary. 

\begin{corollary}\label[corollary]{cor:quant-packing}
Unless \(\NP=\coNP\), the following hold for deterministic
compressions parameterized by the requested packing size \(k\).
\begin{enumerate}[label=\textup{(\roman*)}]
\item For every fixed integer \(d\geq3\), \(d\)\textnormal{-\textsc{Set Matching}}
admits no compression of \(O((k+1)^{d-\varepsilon})\) bits for
any constant \(0<\varepsilon<d\), even on \(d\)-partite instances.
\item For every fixed connected graph \(H\) on at least three
vertices, \(H\)\textnormal{-\textsc{Packing}} admits no compression
of \(O((k+1)^{2-\varepsilon})\) bits for any constant
\(0<\varepsilon<2\), even when \(k|V(H)|=|V(G)|\).
\item For every fixed integer \(d\geq4\), \(K_d\)\textnormal{-\textsc{Packing}}
admits no compression of \(O((k+1)^{d-1-\varepsilon})\) bits
for any constant \(0<\varepsilon<d-1\).
\end{enumerate}
\end{corollary}
 \section{Lower bounds for lossy kernels}\label{sec:lossy}

Finally, we show how to apply \Cref{thm:main} to lossy kernels.
We start with the notion of a gap cross-composition introduced
by Lokshtanov et al.~\cite{lprs}. The gap between the YES and
NO cases ensures that even an approximate solution determines
the exact answer to the input list.

One difficulty remains. Even if we solve the reduced instance
optimally, we still need the original instance to lift the
solution. Our idea is to \emph{perform the lifting before
discarding the original instance}. We show how to do this when
the optimum value of the reduced instance suffices for lifting
and we can list polynomially many candidates for this value.

We give two examples, one for each connective. We use a gap
OR-cross-composition for \textsc{Longest Path} and a gap
AND-cross-composition for \textsc{Chromatic Number}.

\subsection{From approximate kernels to exact compression}

\paragraph{Approximate kernels.}
Let \(\Pi\) be a parameterized optimization problem with
nonnegative values on feasible solutions. Write
\(\operatorname{OPT}(x,k)\) for the optimum value of an instance
\((x,k)\). On infeasible instances we set the optimum to
\(-\infty\) for maximization and \(+\infty\) for minimization.
For \(c\geq1\), a feasible solution of value \(h\) is
\emph{\(c\)-approximate} if \(h\geq\operatorname{OPT}(x,k)/c\)
for maximization or \(h\leq c\operatorname{OPT}(x,k)\) for
minimization.

Fix a constant \(\alpha\geq1\). Following Lokshtanov, Panolan,
Ramanujan, and Saurabh~\cite{lprs}, a deterministic polynomial-size
\emph{\(\alpha\)-approximate kernel} consists of two deterministic
polynomial-time algorithms.
\begin{enumerate}[label=\textup{(\roman*)}]
\item The reduction algorithm maps \((x,k)\) to an instance
\((x',k')\) of \(\Pi\) with \(|x'|+k'\leq p(k)\) for a fixed
polynomial \(p\).
\item Given both instances and a \(c\)-approximate solution of
\((x',k')\), the lifting algorithm returns a \(c\alpha\)-approximate
solution of \((x,k)\), for every \(c\geq1\).
\end{enumerate}
An \emph{\(\alpha\)-approximate compression} may reduce to a
different optimization problem.

\paragraph{Lifting from the optimum value.}
For \(c=1\), the lifting algorithm receives an optimum solution
of the reduced instance. We impose an additional condition.
We say that a kernel admits \emph{lifting from the optimum value}
if there is a deterministic polynomial-time algorithm that,
given \((x,k)\), \((x',k')\), and \(\operatorname{OPT}(x',k')\),
computes the \emph{value} of an \(\alpha\)-approximate solution
of \((x,k)\) whenever \((x,k)\) is feasible. This algorithm
need not construct the solution itself.

\paragraph{Gap cross-compositions.}
We use the definition of Lokshtanov et al.~\cite[Section~7]{lprs}
for OR and extend it to AND. Fix a language \(L\), a polynomial
equivalence relation \(\mathcal R\), a connective
\(\star\in\{\vee,\wedge\}\), and a constant \(\beta\geq1\).
A deterministic \emph{\(\beta\)-gap \(\star\)-cross-composition}
from \(L\) into \(\Pi\) maps each nonempty list \(B\) of \(t\)
compatible strings to an instance \((x,k)\) and an explicitly
encoded positive threshold \(r\). It runs in deterministic
polynomial time and satisfies \(k\leq p(s+\log t)\) for a fixed
polynomial \(p\), where \(s\) is the maximum input length.
The gap is given by
\[
\begin{array}{lcc}
\toprule
 & \star(B)=1 & \star(B)=0\\
\midrule
\text{Maximization} & \operatorname{OPT}(x,k)\geq r
                    & \operatorname{OPT}(x,k)<r/\beta\\
\text{Minimization} & \operatorname{OPT}(x,k)\leq r
                    & \operatorname{OPT}(x,k)>\beta r\\
\bottomrule
\end{array}
\]
For \(\alpha\leq\beta\), the value \(h\) of any
\(\alpha\)-approximate solution therefore satisfies
\[
 \star(B)=
 \begin{cases}
 [\beta h\geq r] & \text{for maximization},\\
 [h\leq\beta r] & \text{for minimization}.
 \end{cases}
 \tag{6}\label{eq:lossy-test}
\]

\paragraph{From an oracle protocol to a compression.}
In the protocol of Lokshtanov et al.~\cite[Section~7]{lprs},
the first player keeps the original instance \((x,k)\) and
sends the reduced instance \((x',k')\) to a computationally
unbounded second player. The second player returns an optimum
solution of \((x',k')\). The first player lifts this solution
and applies \eqref{eq:lossy-test} to the value of the lifted
solution.

Under our additional assumption, the second player need only
return the optimum value. Write \(J\) for the encoding of
\((x',k')\). In both applications, the reply is
\[
    v(J)=\operatorname{OPT}(x',k').
\]
We identify each value with its binary encoding.

Suppose that, given \(J\) alone, we can compute in polynomial
time a list of candidates containing \(v(J)\). The first player
can then try each candidate and keep the set \(R\) of those
that lead to a YES answer. The second player now receives
\(J\) and \(R\) and can decide whether \(v(J)\in R\).
This eliminates the need to send a reply back to the first
player. The pair \((J,R)\) is our compression.

More generally, in \Cref{thm:lossy} a fixed function
\(v\colon\bits^*\to\bits^*\) specifies the reply to each
query \(J\). Two input lists that yield the same \(J\) must
receive the same reply, even if their original instances or
thresholds differ. The algorithm \(D\) lists candidates for
this reply, and \(H\) computes the answer given the correct
reply. We impose no running time bound on computing \(v(J)\).

\begin{theorem}\label{thm:lossy}
Let \(L\) be \(\NP\)-hard under deterministic polynomial-time
many-one reductions. Suppose that \(L\) admits a deterministic
\(\beta\)-gap \(\star\)-cross-composition into a parameterized
optimization problem \(\Pi\), where \(\beta\geq1\) is a constant
and \(\star\in\{\vee,\wedge\}\).
Let \(K\) be a deterministic polynomial-time algorithm that maps
\((x,k)\) to a string \(J\) of length polynomial in \(k\).

Suppose there are a function \(v\colon\bits^*\to\bits^*\) and
deterministic polynomial-time algorithms \(D\) and \(H\) with the
following properties. For every nonempty list \(B\) of compatible
strings, let \((x,k)\) and \(r\) be the output of the
cross-composition and put \(J=K(x,k)\).
\begin{enumerate}[label=\textup{(\roman*)}]
\item \(D(J)\) outputs a list of distinct strings
\(v_1,\ldots,v_m\) containing \(v(J)\).
\item \(H(x,k,r,J,v(J))=\star(B)\).
\end{enumerate}
Then \(\NP=\coNP\).
\end{theorem}

\begin{proof}
The key observation is that we can determine \emph{which replies
would make \(H\) answer YES} without knowing which reply is
correct.

Let \(B\) be a nonempty list of compatible strings. Apply the
gap cross-composition to \(B\) to obtain \((x,k)\) and \(r\),
and put \(J=K(x,k)\). Compute the list \(D(J)=(v_1,\ldots,v_m)\).
While we still have \((x,k)\) and \(r\), run \(H\) once for
each candidate and form the set
\[
    R=\{v_i : i\in[m]\text{ and }H(x,k,r,J,v_i)=1\}.
\]
By condition~\textup{(i)}, the correct reply \(v(J)\) occurs
in the list. Thus we have tested it, even though we do not
know which candidate it is. By condition~\textup{(ii)},
\[
    v(J)\in R
    \quad\Longleftrightarrow\quad
    H(x,k,r,J,v(J))=1
    \quad\Longleftrightarrow\quad
    \star(B)=1.
\]
We can now discard \((x,k)\) and \(r\). The pair \((J,R)\)
determines the answer to \(B\), regardless of how \(H\)
behaves on the other candidates.

This suggests the following parameterized decision problem \(Q\).
Given a string \(J\) and a subset \(R\) of the strings listed
by \(D(J)\), decide whether \(v(J)\in R\). The parameter is
\(|J|\).

We have just shown that the map \(B\mapsto(J,R)\) preserves
the \(\star\)-answer. It runs in deterministic polynomial time,
since we make only polynomially many calls to \(H\). Moreover,
\(|J|\) is polynomially bounded in \(k\), and hence in
\(s+\log t\). Thus we have a deterministic
\(\star\)-cross-composition from \(L\) into \(Q\).

Why does \(Q\) have a polynomial kernel? Here we use the fact
that \(D\) runs in polynomial time on \emph{\(J\) alone}.
The entire list \(D(J)\), and hence also the subset \(R\),
has encoding length polynomial in \(|J|\). The kernelization
can therefore return every valid instance unchanged. It can
check validity in polynomial time by verifying the parameter
and checking that every element of \(R\) occurs in \(D(J)\).
It maps malformed inputs to a fixed NO-instance with
\(R=\varnothing\). At no point does it need to compute \(v(J)\).

We conclude that \(\NP=\coNP\) by \Cref{thm:main}.
\end{proof}

\subsection{Longest Path and Chromatic Number}
We illustrate \Cref{thm:lossy} with only two examples, one
for OR and one for AND. In both cases, the composition consists
of taking the disjoint union of the input graphs. The union
contains a path of length at least \(k\) if and only if
\emph{at least one} of the input graphs does. On the other hand,
the union is \(p\)-colorable if and only if \emph{every} input
graph is \(p\)-colorable.

We measure path length in edges. Thus a path on \(k\) vertices
as in \Cref{cor:list}\ref{item:path} has length \(k-1\).
Following Lokshtanov et al.~\cite{lprs}, we assign a path \(P\)
in an instance \((G,k)\) of \textsc{Longest Path} the value
\(\min\{k+1,|E(P)|\}\).

Lokshtanov et al.~\cite[Theorem~5.12]{lprs17} ruled out
polynomial-size constant-factor approximate compressions for
\textsc{Longest Path} unless \(\NP\subseteq\coNP/\mathrm{poly}\).
Their result allows the lifting algorithm to use an entire
optimum solution of the reduced instance. When the optimum
value suffices for lifting, we obtain a lower bound under
the weaker assumption \(\NP\ne\coNP\).\begin{corollary}\label[corollary]{cor:lossypath}
\label[corollary]{cor:lossycolor}
Unless \(\NP=\coNP\), for every constant \(\alpha\geq1\),
neither of the following problems admits a deterministic
polynomial-size \(\alpha\)-approximate kernel with lifting
from the optimum value for the indicated parameter.
\begin{enumerate}[label=\textup{(\roman*)}]
\item \textnormal{\textsc{Longest Path}}, parameterized by \(k\).
\item \textnormal{\textsc{Chromatic Number}}, parameterized by
the order of a largest connected component, the width of a given
path decomposition, or the width of a given tree decomposition.
\end{enumerate}
\end{corollary}

\begin{proof}
Put \(a=\lceil\alpha\rceil\). We give two deterministic
\(a\)-gap cross-compositions from \SAT, one for each connective.

\smallskip
\noindent\emph{OR-cross-composition for \textsc{Longest Path}.}
We use the construction of Lokshtanov et al.~\cite[Lemmas~8.2
and~8.3]{lprs}, based on the work of Karger, Motwani, and
Ramkumar~\cite{kmr}. Reduce the \(i\)-th \SAT instance to a
graph \(G_i\) and a threshold \(k_i\). We may assume
\(1\leq k_i<|V(G_i)|\) by replacing trivial instances with
fixed instances of the same answer. Thus equality of thresholds
defines a polynomial equivalence relation.

For a common threshold \(k\), output \((G,k)\), where \(G\)
is the disjoint union of the graphs \(G_i\). If any input is
satisfiable, \(G\) contains a path of length at least \(k\).
If all inputs are unsatisfiable, every path in \(G\) has length
less than \(k/a\), since it lies in a single \(G_i\).

\smallskip
\noindent\emph{AND-cross-composition for \textsc{Chromatic Number}.}
We adapt the disjoint union construction for \colprob{}.
Bodlaender et al.~\cite[Section~5]{bdfh} used it for the variant
in which a tree decomposition and a proper \(4\)-coloring are
given. Fellows and Jansen~\cite{FJ14} used it for \colprob{}
parameterized by the order of a largest connected component.

To obtain the approximation gap, choose a fixed integer \(p\geq4\)
such that \(\binom{p}{\lfloor p/2\rfloor}>ap\). By Wrochna and
\v{Z}ivn\'y~\cite[Theorem~2.2]{WZ20}, we can reduce each \SAT
instance in polynomial time to a graph \(G_i\) with
\(\chi(G_i)\leq p\) in the YES case and
\(\chi(G_i)>ap\) in the NO case. Since
\[
   \chi(G_1\mathbin{\dot\cup}\cdots\mathbin{\dot\cup}G_t)
   =\max_{i\in[t]}\chi(G_i),
\]
the union is \(p\)-colorable if all inputs are satisfiable
and needs more than \(ap\) colors if even one is unsatisfiable.
This gives an \(a\)-gap AND-cross-composition with threshold \(p\).

Each \(G_i\) has order polynomial in the maximum input length
\(s\). This bounds the order of every connected component of
the union. Taking \(V(G_1),\ldots,V(G_t)\) as consecutive bags
gives a path decomposition, hence also a tree decomposition,
of width polynomial in \(s\).

\smallskip
\noindent\emph{Applying \Cref{thm:lossy}.}
Suppose that either problem admits a kernel as in the statement.
Let \(K\) be its reduction algorithm and \(v(J)\) the optimum
value of the reduced instance. If the reduced graph has \(n'\)
vertices, \(D(J)\) lists the integers from \(0\) to \(n'\).
For \textsc{Longest Path} we also include \(-\infty\) to cover
the empty graph.

For each candidate, \(H\) runs the lifting procedure with that
candidate as the reduced optimum. If the procedure returns a
value \(h\) within its polynomial time bound, \(H\) tests
\(ah\geq k\) for \textsc{Longest Path} and \(h\leq ap\) for
\textsc{Chromatic Number}. Otherwise it returns \(0\).
Both cross-compositions produce feasible instances. Hence, for
the true optimum \(v(J)\), the procedure returns the value of
an \(\alpha\)-approximate solution. By~\eqref{eq:lossy-test},
the first test recovers the OR-answer and the second recovers
the AND-answer. In either case \Cref{thm:lossy} gives
\(\NP=\coNP\).
\end{proof}

\paragraph{Use of generative AI.}
The authors used ChatGPT by OpenAI to explore proof strategies,
develop mathematical arguments, and assist in drafting and
revising the manuscript. The authors take full responsibility
for the content of the paper, including the correctness of
all results and proofs.

 \bibliographystyle{siam}
 \bibliography{or-and-cross-composition-manuscript-v6}

\begin{thebibliography}{10}

\bibitem{AroraBarak09}
{\sc S.~Arora and B.~Barak}, {\em Computational Complexity: A Modern Approach},
  Cambridge University Press, 2009.

\bibitem{bdfh}
{\sc H.~L. Bodlaender, R.~G. Downey, M.~R. Fellows, and D.~Hermelin}, {\em On
  problems without polynomial kernels}, Journal of Computer and System
  Sciences, 75 (2009), pp.~423--434.

\bibitem{bjk}
{\sc H.~L. Bodlaender, B.~M.~P. Jansen, and S.~Kratsch}, {\em Kernelization
  lower bounds by cross-composition}, SIAM Journal on Discrete Mathematics, 28
  (2014), pp.~277--305.

\bibitem{BTY11}
{\sc H.~L. Bodlaender, S.~Thomass{\'e}, and A.~Yeo}, {\em Kernel bounds for
  disjoint cycles and disjoint paths}, Theoretical Computer Science, 412
  (2011), pp.~4570--4578.

\bibitem{clrs}
{\sc T.~H. Cormen, C.~E. Leiserson, R.~L. Rivest, and C.~Stein}, {\em
  Introduction to Algorithms}, MIT Press, third~ed., 2009.

\bibitem{CyganFKLMPPS15}
{\sc M.~Cygan, F.~V. Fomin, {\L}.~Kowalik, D.~Lokshtanov, D.~Marx,
  M.~Pilipczuk, M.~Pilipczuk, and S.~Saurabh}, {\em Parameterized Algorithms},
  Springer, Cham, 2015.

\bibitem{CKPPW14}
{\sc M.~Cygan, S.~Kratsch, M.~Pilipczuk, M.~Pilipczuk, and M.~Wahlstr{\"o}m},
  {\em Clique cover and graph separation: New incompressibility results}, ACM
  Transactions on Computation Theory, 6 (2014), pp.~6:1--6:19.

\bibitem{dell}
{\sc H.~Dell}, {\em {AND}-compression of {NP}-complete problems: Streamlined
  proof and minor observations}, Algorithmica, 75 (2016), pp.~403--423.

\bibitem{DMpacking}
{\sc H.~Dell and D.~Marx}, {\em Kernelization of packing problems}, in
  Proceedings of the 23rd Annual {ACM-SIAM} Symposium on Discrete Algorithms
  ({SODA}), SIAM, 2012, pp.~68--81.

\bibitem{dvm}
{\sc H.~Dell and D.~van Melkebeek}, {\em Satisfiability allows no nontrivial
  sparsification unless the polynomial-time hierarchy collapses}, Journal of
  the ACM, 61 (2014), pp.~23:1--23:27.

\bibitem{DowneyF99}
{\sc R.~G. Downey and M.~R. Fellows}, {\em Parameterized Complexity}, Springer,
  New York, 1999.

\bibitem{DowneyF13}
\leavevmode\vrule height 2pt depth -1.6pt width 23pt, {\em Fundamentals of
  Parameterized Complexity}, Springer, London, 2013.

\bibitem{drucker}
{\sc A.~Drucker}, {\em New limits to classical and quantum instance
  compression}, SIAM Journal on Computing, 44 (2015), pp.~1443--1479.

\bibitem{FJ14}
{\sc M.~R. Fellows and B.~M.~P. Jansen}, {\em {FPT} is characterized by useful
  obstruction sets: Connecting algorithms, kernels, and quasi-orders}, ACM
  Transactions on Computation Theory, 6 (2014), pp.~16:1--16:26.

\bibitem{FlumG06}
{\sc J.~Flum and M.~Grohe}, {\em Parameterized Complexity Theory}, Springer,
  Berlin, Heidelberg, 2006.

\bibitem{FominLSZ19}
{\sc F.~V. Fomin, D.~Lokshtanov, S.~Saurabh, and M.~Zehavi}, {\em
  Kernelization: Theory of Parameterized Preprocessing}, Cambridge University
  Press, 2019.

\bibitem{fs}
{\sc L.~Fortnow and R.~Santhanam}, {\em Infeasibility of instance compression
  and succinct {PCPs} for {NP}}, Journal of Computer and System Sciences, 77
  (2011), pp.~91--106.
\newblock A preliminary version appeared at {STOC} 2008.

\bibitem{gj}
{\sc M.~R. Garey and D.~S. Johnson}, {\em Computers and Intractability: A Guide
  to the Theory of {NP}-Completeness}, W. H. Freeman, 1979.

\bibitem{census}
{\sc C.~Gla{\ss}er and L.~A. Hemaspaandra}, {\em A moment of perfect clarity
  {I}: The parallel census technique}, ACM SIGACT News, 31 (2000), pp.~37--42.

\bibitem{GS19}
{\sc G.~C.~M. Gomes and I.~Sau}, {\em Finding cuts of bounded degree:
  Complexity, {FPT} and exact algorithms, and kernelization}, in 14th
  International Symposium on Parameterized and Exact Computation ({IPEC} 2019),
  vol.~148 of Leibniz International Proceedings in Informatics, Schloss
  Dagstuhl -- Leibniz-Zentrum f{\"u}r Informatik, 2019, pp.~19:1--19:15.

\bibitem{HemaspaandraO02}
{\sc L.~A. Hemaspaandra and M.~Ogihara}, {\em The Complexity Theory Companion},
  Springer, Berlin, Heidelberg, 2002.

\bibitem{hw}
{\sc D.~Hermelin and X.~Wu}, {\em Weak compositions and their applications to
  polynomial lower bounds for kernelization}, in Proceedings of the 23rd Annual
  ACM-SIAM Symposium on Discrete Algorithms (SODA), SIAM, 2012, pp.~104--113.

\bibitem{kmr}
{\sc D.~R. Karger, R.~Motwani, and G.~D.~S. Ramkumar}, {\em On approximating
  the longest path in a graph}, Algorithmica, 18 (1997), pp.~82--98.

\bibitem{KL26}
{\sc S.~Kratsch and V.~B. Le}, {\em On polynomial kernelization for {Stable
  Cutset}}, Discrete Applied Mathematics, 383 (2026), pp.~184--202.

\bibitem{lprs17}
{\sc D.~Lokshtanov, F.~Panolan, M.~S. Ramanujan, and S.~Saurabh}, {\em Lossy
  kernelization}, in Proceedings of the 49th Annual ACM SIGACT Symposium on
  Theory of Computing (STOC), ACM, 2017, pp.~224--237.

\bibitem{lprs}
{\sc D.~Lokshtanov, F.~Panolan, M.~S. Ramanujan, and S.~Saurabh}, {\em Lossy
  kernelization}, SIAM Journal on Computing, 55 (2026), pp.~1032--1097.

\bibitem{Papadimitriou94}
{\sc C.~H. Papadimitriou}, {\em Computational Complexity}, Addison-Wesley,
  Reading, MA, 1994.

\bibitem{shoup}
{\sc V.~Shoup}, {\em A Computational Introduction to Number Theory and
  Algebra}, Cambridge University Press, second~ed., 2009.

\bibitem{Sipser13}
{\sc M.~Sipser}, {\em Introduction to the Theory of Computation}, Cengage
  Learning, third~ed., 2013.

\bibitem{stinson02}
{\sc D.~R. Stinson}, {\em Universal hash families and the leftover hash lemma,
  and applications to cryptography and computing}, Journal of Combinatorial
  Mathematics and Combinatorial Computing, 42 (2002), pp.~3--31.

\bibitem{vv}
{\sc L.~G. Valiant and V.~V. Vazirani}, {\em {NP} is as easy as detecting
  unique solutions}, Theoretical Computer Science, 47 (1986), pp.~85--93.

\bibitem{WZ20}
{\sc M.~Wrochna and S.~{\v Z}ivn{\'y}}, {\em Improved hardness for
  {$H$}-colourings of {$G$}-colourable graphs}, in Proceedings of the 31st
  Annual {ACM-SIAM} Symposium on Discrete Algorithms ({SODA}), SIAM, 2020,
  pp.~1426--1435.

\end{thebibliography}
\end{document}